\documentclass[a4paper,11pt,reqno]{amsart}
\usepackage{cite}
\usepackage{amssymb, amsmath, bm}
\usepackage{mathrsfs}
\usepackage{appendix}

\allowdisplaybreaks

\newtheorem{thm}{Theorem}[section]
\newtheorem{prp}[thm]{Proposition}
\newtheorem{lem}[thm]{Lemma}
\newtheorem{dfn}[thm]{Definition}

\newtheorem{cor}[thm]{Corollary}
\newtheorem{example}[thm]{Example}

\newtheorem{remark}[thm]{Remark}

\newenvironment{prf}{\noindent {\it Proof.}  }{\hfill $\Box$}

\newcommand{\pa}{\partial}

\newcommand\fg{\mathfrak{g}}
\newcommand\Z{\mathbb{Z}}
\newcommand\C{\mathbb{C}}

\newcommand{\res}{\mathrm{Res}}

\begin{document}

\title[]{Bi-Hamiltonian Structures of the Modified Toda Hierarchy:
Bigraded Reductions and Logarithmic Flows}
\author[]{Yi Yang$^*$ }
	\thanks{*Corresponding author.}
\dedicatory {College of Mathematics and Informatics,\\ South China Agricultural University
\\
Guangzhou, 510642, China  \\
Email address:   yangy875@mail2.sysu.edu.cn}
\begin{abstract}
We construct two distinct bi-Hamiltonian structures for the
modified Toda hierarchy using coupled $R$-matrices adapted
to the $\Delta$- and $\Delta^*$-projections. The two choices
have different reduction properties: the quadratic Poisson
tensor associated with one choice descends directly to the
bigraded modified Toda hierarchy, whereas the other does not.
For the former choice, Dirac reduction of the linear Poisson tensor
yields a Poisson tensor compatible with the restricted quadratic
tensor. We give explicit formulas for both reduced tensors for the bigraded modified Toda hierarchy.
We further construct Hamiltonians for the logarithmic flows
of the extended bigraded modified Toda hierarchy and establish
their bi-Hamiltonian structures with
respect to the same reduced Poisson  pair.
\end{abstract}

\maketitle

% ======================================================================
\section*{Introduction}
Hamiltonian structures are an important foundation for studying the
integrability of nonlinear evolution equations, providing a framework
based on Poisson geometry for analyzing their dynamics and conserved
quantities. Bi-Hamiltonian theory~\cite{Magri1978} provides a
recursive scheme for constructing Hamiltonians in involution and
commuting flows from two compatible Poisson structures, thereby
connecting sequences of conservation laws with integrable hierarchies.
The construction of compatible Hamiltonian structures is therefore
one of the central problems in the theory of integrable systems.  For systems admitting a Lax formulation,
the classical $R$-matrix method provides a systematic algebraic route to
Poisson brackets. The basic framework was laid down by
Semenov-Tyan-Shanskii~\cite{STS-rmatix} and subsequently extended by
Oevel and Ragnisco~\cite{Oevel-poibracket} and by Li and
Parmentier~\cite{Li-nolinear} to wider classes of $R$-matrices,
yielding, under suitable conditions, constructions of linear, quadratic
and higher Poisson structures.  This method and its generalizations have been successfully
applied to the Toda and relativistic Toda lattices,
the two-dimensional and extended bigraded Toda hierarchies,
and the two-component BKP hierarchy, together with their
reductions~\cite{Suris-quad,Oevel-quad,Hamil-2toda,Carlet2006,Hamil2bkp-2toda}.

The modified Toda (mToda) hierarchy is a two-component
generalization of the first modified KP hierarchy,
described by a pair of Lax operators $(L_1,L_2)$.
Its equivalent bilinear and Lax formulations, Miura links
with the Toda hierarchy, and Darboux transformations have
been established within Sato theory~\cite{Rui2024}.
It also contains the constrained Toda (C-Toda)
hierarchy~\cite{KricheverZabrodin2022} and the Toda hierarchy
with a constraint of type B
(B-Toda)~\cite{KricheverZabrodin2023} as
subhierarchies~\cite{Rui2024}.
Moreover, the Miura links account for relations between
the large BKP and Toda tau
functions~\cite{GuanWangRuiCheng2025}. Despite these developments, compatible Hamiltonian structures
for the mToda hierarchy have not yet been established.

Our first main result is a bi-Hamiltonian formulation of
the mToda hierarchy on the coupled algebra
\[
    \mathfrak g
    =\mathcal F(\Delta)\times\mathcal F(\Delta^{*}),
    \qquad
    \Delta=\Lambda-1,\quad
    \Delta^{*}=\Lambda^{-1}-1,
\]
where $\Lambda$ denotes the lattice shift operator.
The $R$-matrix adapted to $\Delta$- and $\Delta^{*}$-projections
induces a linear Poisson structure.
The construction of a compatible quadratic structure,
however, encounters an obstruction: the skew-symmetric
part of $R$ does not satisfy the modified Yang--Baxter
equation required by the standard quadratic construction.
To overcome this obstruction, we extend Oevel's
auxiliary-operator construction for the modified lattice
KP hierarchy~\cite{Oevel-quad} to $\mathfrak g$ within
Suris' generalized quadratic framework~\cite{Suris-quad}.
The auxiliary operators $A_1,A_2,S_1,S_2$ are chosen
to satisfy
\[
    R=A_1+S_1=A_2+S_2,
    \qquad
    A_i^{*}=-A_i,\quad S_1^{*}=S_2,
\]
together with the homomorphism identities (see \eqref{s1-a2}, \eqref{s2-a1}).
This yields a quadratic Poisson structure compatible with
the linear Poisson structure.

An important reduction of mToda is the $(N,M)$-bigraded
modified Toda hierarchy (BMTH), whose fermionic bilinear
formulation is obtained from highest-weight representations
of the affine Lie algebra
$\widetilde{\mathfrak{sl}}_{N+M}$~\cite{YangRuiCheng2024}.
It is defined by the constraints
\[
    L_1^N=L_2^M=\mathcal L,
    \qquad
    \mathcal L(1)=0,
\]
which identify the two powers with a single finite-band
operator whose coefficients sum to zero.
Although these constraints are preserved by the mToda flows,
the restriction of its Poisson structures requires a
separate analysis.

Our second main result is the Hamiltonian theory of the BMTH. We prove that the quadratic Poisson tensor
$\mathcal{Q}_{2}$ constructed
for the mToda hierarchy directly induces a Poisson
structure on the BMTH phase space.
The reduced one coincides with that obtained by Oevel
for the general flows of the modified lattice KP hierarchy
on finite-band Lax operators satisfying
$\mathcal L(1)=0$~\cite[Remark~17]{Oevel-quad}.
However, the corresponding reduction of the linear Poisson
structure was not given there. Within the general framework of nonlocal Dirac
reduction~\cite{DeSoleKacValeri2014,DeSoleKacValeriWakimoto2019,Hamil-2toda},
we carry out a formal Dirac reduction for the BMTH
and obtain an explicit first Poisson tensor $\mathcal{Q}_{1}$ compatible
with the reduced quadratic one.
The resulting pair yields bi-Hamiltonian representations
and Hamiltonian recursion relations for both families
of BMTH flows.

Logarithmic flows provide an important means of extending
integrable hierarchies, with close connections to
Gromov--Witten theory and toroidal Lie algebras.
For example, distinguished tau functions of the extended
Toda hierarchy and its bigraded generalization give
the all-genus Gromov--Witten partition functions of
$\mathbb{P}^{1}$ and its two-point orbifolds,
respectively~\cite{CarletDubrovinZhang2004,CarletVanDeLeur2013}.
Adding logarithmic flows to the BMTH yields the extended
bigraded modified Toda hierarchy (EBMTH), whose Lax
and bilinear formulations have been established
in~\cite{YangRuiCheng2024}.
This hierarchy is also related to the toroidal Lie algebra
$\mathfrak{sl}_{N+M}^{\mathrm{tor}}$.

Our third main result establishes a bi-Hamiltonian
formulation of the EBMTH.
Using the logarithmic variation formula
of~\cite{Carlet2006}, we construct the Hamiltonians
\[
    \mathcal H_m^{\log}
    =\frac{2}{m}\left\langle
        \mathcal L^m
        \left(\log\mathcal L-\frac{\nu}{m}\right)
      \right\rangle,
    \qquad
    \nu=\frac{1}{2N}+\frac{1}{2M},
    \quad m\geq1,
\]
and prove that the same pair of reduced Poisson tensors
$\mathcal Q_1$ and $\mathcal Q_2$ yields bi-Hamiltonian
representations and Hamiltonian recursion relations
for the logarithmic flows.

The paper is organized as follows.
Section~1 reviews the $R$-matrix construction of Poisson
brackets and the difference-operator calculus used throughout.
Section~2 constructs compatible Hamiltonian structures
for the mToda hierarchy and establishes its
bi-Hamiltonian formulation.
Section~3 derives the Hamiltonian structures of the BMTH,
including the formal nonlocal Dirac reduction.
Section~4 establishes the bi-Hamiltonian formulation
and Hamiltonian recursion relations for the logarithmic
flows of the EBMTH. Appendix~A contains the alternative $R$-matrix
construction for the MTH.

\section{Preliminaries}
We first review the basic definitions
and relations for the formal  difference operators needed in the
subsequent Hamiltonian constructions.  We then recall the $R$-matrix construction of linear Poisson
brackets and Suris's generalized construction of compatible
quadratic brackets.
\subsection{The formal pseudo difference operators}

Let $\mathcal F$ be the commutative algebra of finitely supported coefficient functions on $\mathbb Z$. For $f\in\mathcal F$ and $j\in\mathbb Z$, write $f^{(j)}(s)=f(s+j)$.
Define the shift operator by $\Lambda(f)=f^{(1)}$ and the difference
operator by $\Delta=\Lambda-1$.

Denote by $\mathcal{F}[[\Lambda,\Lambda^{-1}]]$ the space of the formal pseudo difference operators, which consists of all expressions of the form $A=\sum\limits_{m\in \mathbb{Z}}a_m(s)\Lambda^m,$ where $a_m(s)\in\mathcal{F}.$
 Consider the following  two subspaces of $\mathcal{F}[[\Lambda,\Lambda^{-1}]]$
\begin{align*}
\mathcal{F}(\Lambda)&=\{\sum\limits_{m\in \mathbb{Z}}a_m(s)\Lambda^m|\text{$a_m(s)\in\mathcal{F}$ such that $a_i=0$ for $i\ll0$ }\},\\
\mathcal{F}(\Lambda^{-1})&=\{\sum\limits_{m\in \mathbb{Z}}a_m(s)\Lambda^m|\text{$a_m(s)\in\mathcal{F}$ such that $a_i=0$ for $i\gg0$ }\}.
\end{align*}
These are associative algebras with multiplication determined by
\[
 \Lambda\cdot f=\Lambda(f)\Lambda,\qquad f\in\mathcal F.
\]
Here $\Lambda\cdot f$ denotes the product of $\Lambda$ with the
multiplication operator $f$, while $\Lambda(f)$ denotes the action
of $\Lambda$ on $f$.

For $A=\sum_j a_j\Lambda^j$, its formal adjoint is
\[
 A^*=\sum_j\Lambda^{-j}\cdot a_j.
\]
In particular, introduce the adjoint of $\Delta$ by $\Delta^*=\Lambda^{-1}-1$, and define the following multiplication operations,  for any
$j\in \mathbb{Z}$
\begin{align*}
&\Delta^j\cdot f=\sum_{i=0}^\infty\binom{j}{i}(\Delta^i(f))^{(j-i)}\Delta^{j-i},\quad(\Delta^*)^j\cdot f=\sum_{i=0}^\infty\binom{j}{i}((\Delta^*)^i(f))^{(-j+i)}\cdot(\Delta^*)^{j-i}.
\end{align*}
This gives the associative rings $\mathcal{F}(\Delta)$ and $\mathcal{F}(\Delta^*)$.
It follows from
the following expansions
\begin{align}
(\Delta+1)^{-1}=\Delta^{-1}\sum_{k=0}^{\infty}(-\Delta^{-1})^k,&\quad (\Delta^*+1)^{-1}=\Delta^{*-1}\sum_{k=0}^{\infty}(-\Delta^{*-1})^k,\label{delta-lambda}\\
(\Lambda-1)^{-1}=\sum_{k=1}^{\infty}\Lambda^{-k},&\quad
(\Lambda^{-1}-1)^{-1}=\sum_{k=1}^{\infty}\Lambda^k,\label{lambda-delta}
\end{align}
 that $$\mathcal{F}(\Lambda^{-1})=\mathcal{F}(\Delta),\quad \mathcal{F}(\Lambda)=\mathcal{F}(\Delta^{*}). $$

For any formal difference operators of the form $A=\sum\limits_{m\in \mathbb{Z}}a_m(s)p^m$,  where $p\in\{\Lambda,\Delta,\Delta^*\}$, let $(\quad)_{p,I}$ denote the projections
 \begin{align*}
&(A)_{p,I}=\sum\limits_{m\in I}a_mp^m,\quad \text{where $I$ is the subset of $\mathbb{Z}$.}
\end{align*}
Hence associative rings $\mathcal{F}(\Delta)$ and $\mathcal{F}(\Delta^*)$  admit the following decompositions
 \begin{align*}
\mathcal{F}(\Delta)=\mathcal{F}(\Delta)_{\Delta,\geq1}+\mathcal{F}(\Delta)_{\Delta,\leq0},\quad \mathcal{F}(\Delta^*)=\mathcal{F}(\Delta^*)_{\Delta^*,\geq1}+\mathcal{F}(\Delta^*)_{\Delta^*,\leq0}
\end{align*}
 and
 \begin{align*}
\mathcal{F}(\Delta)_{\Delta,\geq1}\subset\mathcal{F}(\Delta^*)_{\Delta^*,\leq0},\quad
\mathcal{F}(\Delta^*)_{\Delta^*,\geq1}\subset\mathcal{F}(\Delta)_{\Delta,\leq0}.
\end{align*}
by using \eqref{delta-lambda} and $\Delta=-\Lambda\Delta^*$.

For a difference operator $A$, write
$A_0=(A)_{\Lambda,[0]}$ and set
\[
 D(A)=A_{\Lambda,>0}-A_{\Lambda,<0}.
\]
For $A=\sum_m a_m(s)\Lambda^m\in\mathcal F(\Delta)$ and
$B=\sum_m b_m(s)\Lambda^m\in\mathcal F(\Delta^*)$, define
\begin{align*}
 \alpha(A)
   &=(A\Delta^{-1})_{\Lambda,[0]}
     =\sum_{m>0}a_m(s)=A_{\Lambda,>0}(1),\\
 \beta(B)
   &=(B(\Delta^*)^{-1})_{\Lambda,[0]}
     =\sum_{m<0}b_m(s)=B_{\Lambda,<0}(1).
\end{align*}
Here $A_{\Lambda,>0}(1)$ denotes the action of
$A_{\Lambda,>0}$ on constant $1$.
Thus $\alpha:\mathcal F(\Delta)\to\mathcal F$ and
$\beta:\mathcal F(\Delta^*)\to\mathcal F$ are linear maps.

The projections in the two operators are related as follows.
\begin{lem}[\cite{Rui2024}]\label{lemma:relation}
For $A\in\mathcal F(\Delta)$ and $B\in\mathcal F(\Delta^*)$,
the following identities hold:
\begin{align}
 A_{\Delta,\geq0}=A_{\Lambda,\geq0},&\qquad
 A_{\Delta,[0]}=A_{\Lambda,\geq0}(1),
 \label{ALambda>0}\\
 B_{\Delta^*,\geq0}=B_{\Lambda,\leq0},&\qquad
 B_{\Delta^*,[0]}=B_{\Lambda,\leq0}(1),
 \label{ALambda<0}\\
 A_{\Delta,\geq1}=A_{\Lambda,\geq1}-\alpha(A),&\qquad
 B_{\Delta^*,\geq1}=B_{\Lambda,<0}-\beta(B).
 \label{dalta-adjoint}
\end{align}
\end{lem}
\begin{prf}
The identities \eqref{ALambda>0} and \eqref{ALambda<0}
were proved in \cite{Rui2024}. They imply
\[
 A_{\Delta,\geq1}
 =A_{\Lambda,\geq0}-A_{\Lambda,\geq0}(1)
 =A_{\Lambda,\geq1}-\alpha(A).
\]
Similarly for $ B_{\Delta^*,\geq1}$.
\end{prf}
\begin{cor}\label{cor:relation}
For $A\in\mathcal F(\Delta^*)$ and $B\in\mathcal F(\Delta)$, we have
\begin{align}
&[A_{\Delta^*,\geq1},B]_{\Delta,\geq1}+[A,B_{\Delta,\geq1}]_{\Delta^*,\geq1}+[B_{\Delta,\geq1},A_{\Delta^*,\geq1}]=0.\label{commuAB}
\end{align}
\end{cor}
\begin{prf}
Let $C$ denote the left-hand side of \eqref{commuAB}.
The order bounds imply
\[
 [A_{\Delta^*,\geq1},B_{\Delta,\leq0}]_{\Lambda,\geq1}=0,
 \qquad
 [A_{\Delta^*,\leq0},B_{\Delta,\geq1}]_{\Lambda,<0}=0.
\]
Using \eqref{dalta-adjoint}, we obtain
\begin{align*}
 C_{\Lambda,\geq1}
 &=[A_{\Delta^*,\geq1},B_{\Delta,\geq1}]_{\Lambda,\geq1}
   +[B_{\Delta,\geq1},A_{\Delta^*,\geq1}]_{\Lambda,\geq1}=0,\\
 C_{\Lambda,<0}
 &=[A_{\Delta^*,\geq1},B_{\Delta,\geq1}]_{\Lambda,<0}
   +[B_{\Delta,\geq1},A_{\Delta^*,\geq1}]_{\Lambda,<0}=0.
\end{align*}
Each projected operator in the definition of $C$
annihilates $1$, so $C(1)=0$. Therefore $C_0=0$ as well.
\end{prf}
\subsection{The bilinear form and adjoints of linear maps}
Introduce the following notations \begin{align*}
&\res A=a_{0},\quad \langle A\rangle=\sum_{s\in \Z}\res A(s)=\sum_{s\in\Z}a_{0}(s).
\end{align*}
The following lemma expresses the residue of a commutator
as a total difference.
\begin{lem}[\cite{Oevel-quad}]\label{mth:finite-primitive}
For $U=\sum_j u_j\Lambda^j$ and $V=\sum_j v_j\Lambda^j$
in the same one-sided Laurent algebra, put
\begin{equation}\label{mth:primitive-formula}
 h(U,V)=\sum_{j>0}(1+\Lambda+\cdots+\Lambda^{j-1})
       \bigl(v_{-j}u_j^{(-j)}-u_{-j}v_j^{(-j)}\bigr).
\end{equation}
Then $[U,V]_{\Lambda,[0]}=(\Lambda-1)h(U,V)$.
\end{lem}

Both $\mathcal F(\Delta)$ and $\mathcal F(\Delta^*)$ carry the
nondegenerate symmetric invariant bilinear form
\[
 \langle A,B\rangle=\langle AB\rangle=\langle BA\rangle,
\]
where the last equality follows from Lemma~\ref{mth:finite-primitive}. Throughout, dual spaces are understood with respect to this bilinear form. For a subspace $\mathcal S$, denote its dual space by $\mathcal S^*$.  For example, one has
\begin{align*}
&(\mathcal{F}(\Delta)_{\Lambda,\geq k})^*=\mathcal{F}(\Delta)_{\Lambda,\leq -k},\quad (\mathcal{F}(\Delta)_{\Lambda,\leq k})^*=\mathcal{F}(\Delta)_{\Lambda,\geq -k},\\
&(\mathcal{F}(\Delta^*)_{\Lambda,\leq k})^*=\mathcal{F}(\Delta^*)_{\Lambda,\geq -k},\quad (\mathcal{F}(\Delta^*)_{\Lambda,\geq k})^*=\mathcal{F}(\Delta^*)_{\Lambda,\leq -k}.
\end{align*}

For a linear map $B$, we denote its adjoint with respect to the
corresponding bilinear forms by $B^*$. It is characterized by
\[
 \langle B(X),Y\rangle=\langle X,B^*(Y)\rangle.
\]

\begin{lem}\label{mth:basic-adjoints}
The maps
$D,\alpha,\beta$ satisfy
\[
 D^*=-D,\qquad
 \alpha^*(X)=\Delta^{-1}X_0,\qquad
 \beta^*(X)=(\Delta^*)^{-1}X_0.
\]
\end{lem}
\begin{prf}
The identities
\begin{equation}\label{mth:projection-adjoints}
 \langle X_{\Lambda,>0}Y\rangle
 =\langle XY_{\Lambda,<0}\rangle,\qquad
 \langle X_{\Lambda,<0}Y\rangle
 =\langle XY_{\Lambda,>0}\rangle.
\end{equation}
give $D^*=-D$. If $X=\sum_jx_j\Lambda^j$, then
\begin{align*}
 &\langle\alpha(X)Y\rangle
 =\big\langle\big(\sum_{j>0}x_j\big)Y_0\big\rangle
 =\langle X\Delta^{-1}Y_0\rangle,\\
 &\langle\beta(X)Y\rangle
 =\big\langle\big(\sum_{j<0}x_j\big)Y_0\big\rangle
 =\langle X(\Delta^*)^{-1}Y_0\rangle.
\end{align*}
These prove the formulas for $\alpha^*$ and $\beta^*$.
\end{prf}

For $f\in\mathcal F$, define the map $\rho$ by
\begin{equation}\label{mth:rho}
 \rho\colon f(s)\mapsto\sum_{j<s}f(j)-\sum_{j>s}f(j).
\end{equation}
Reindexing the sums in \eqref{mth:rho} gives $\rho\Lambda=\Lambda\rho$.
 By definition,
\begin{equation}\label{mth:rho-difference}
 \rho(\Delta(f))=\Delta(\rho(f))=(\Lambda+1)(f).
\end{equation}
Since $\Delta^*=-\Lambda^{-1}\Delta$, it follows that
\begin{align}
 \Delta(\rho(f)-f)&=2f, \label{mth:rho-minus}\\
 \Delta^*(\rho(f)+f)&=-2f. \label{mth:rho-plus}
\end{align}
Moreover, interchanging the summation indices in
$\langle\rho(f)g\rangle$ gives
\[
 \langle\rho(f)g\rangle=-\langle f\rho(g)\rangle,
 \qquad f,g\in\mathcal F.
\]
Hence $\rho^*=-\rho$.

\begin{lem}\label{alt:mth:rho-telescoping}
For $f\in\mathcal F$ and $m\geq1$, we have
\[
 \begin{aligned}
  (\Lambda^m-1)(\rho(f)-f)
  &=2\sum_{j=0}^{m-1}\Lambda^j(f),\\
  (\Lambda^m-1)(\rho(f)+f)
  &=2\sum_{j=1}^{m}\Lambda^j(f).
 \end{aligned}
\]
\end{lem}
\begin{prf}
Applying $-\Lambda$ to \eqref{mth:rho-plus} gives
$\Delta(\rho(f)+f)=2\Lambda(f)$.
Summing the shifts $\Lambda^j$, $0\leq j<m$, of this identity
and of \eqref{mth:rho-minus} gives the result, since
$\sum_{j=0}^{m-1}\Lambda^j\Delta=\Lambda^m-1$.
\end{prf}

\begin{lem}\label{mth:rho-conjugation-lemma}
For $f\in\mathcal F$, we have
\begin{equation}\label{mth:rho-conjugations}
 \begin{aligned}
  \rho(f)-f-2\Delta^{-1}\cdot f
  &=\Delta^{-1}\cdot
    \Lambda\bigl(\rho(f)-f\bigr)\cdot\Delta,\\
  \rho(f)+f+2(\Delta^*)^{-1}\cdot f
  &=(\Delta^*)^{-1}\cdot
    \Lambda^{-1}\bigl(\rho(f)+f\bigr)\cdot\Delta^*.
 \end{aligned}
\end{equation}
\end{lem}
\begin{prf}
For any coefficient function $g$,
\begin{equation}\label{mth:delta-product}
 \Delta\cdot g=\Lambda(g)\cdot\Delta+\Delta(g),\qquad
 \Delta^*\cdot g=\Lambda^{-1}(g)\cdot\Delta^*+\Delta^*(g).
\end{equation}
Substitute $g=\rho(f)-f$ in the first identity and $g=\rho(f)+f$
in the second. By \eqref{mth:rho-minus} and \eqref{mth:rho-plus},
the last terms are $2f$ and $-2f$, respectively. Multiplying on
the left by the respective inverses gives \eqref{mth:rho-conjugations}.
\end{prf}

\subsection{Linear and quadratic brackets from an $R$-matrix}

To apply the $R$-matrix formalism to the modified Toda hierarchy,
consider the associative algebra
\[
 \fg=\mathcal F(\Delta)\times\mathcal F(\Delta^*)
\]
with componentwise multiplication. For $(X,Y),(\widehat X,\widehat Y)\in\fg$,
the Lie bracket and the inner product form are given by
\begin{align*}
 [(X,\widehat X),(Y,\widehat Y)]
 &=([X,Y],[\widehat X,\widehat Y]),\quad
 \langle(X,\widehat X),(Y,\widehat Y)\rangle
 =\langle X Y\rangle+\langle \widehat X\widehat Y\rangle,
\end{align*}
For $\boldsymbol X=(X,\widehat X)\in\fg$, we also write
$(\boldsymbol X)_1=X$ and $(\boldsymbol X)_2=\widehat X$.

Using the inner product above, we identify $\fg$ with its dual space $\fg^*$
\begin{align*}
\fg^*=\mathcal{F}(\Delta)^*\times\mathcal{F}(\Delta^*)^*=\mathcal{F}(\Delta)\times\mathcal{F}(\Delta^*)=\fg
\end{align*}
Thus, at each $\mathbf A\in\fg$, the tangent and cotangent spaces are
\[
 T_{\mathbf A}\fg=\fg,\qquad T_{\mathbf A}^*\fg=\fg^*=\fg.
\]
We write $df$ for the variational gradient $\delta f/\delta\mathbf A$
of a lattice functional $f$ at $\mathbf A$, so that
\[
 \delta f(\mathbf A)
 =\left\langle \delta\mathbf A,
   \frac{\delta f}{\delta\mathbf A}\right\rangle.
\]

Next let us briefly review the construction of linear and quadratic
brackets by the $R$-matrix formalism, following
\cite{Hamil-2toda,STS-rmatix,Oevel-poibracket,Li-nolinear,
Hamil2bkp-2toda,Oevel-quad,Suris-quad}. A linear map $R:\fg\to\fg$ is called an $R$-matrix
if the operation
\[
 [\boldsymbol X,\boldsymbol Y]_R=[R(\boldsymbol X),\boldsymbol Y]+[\boldsymbol X,R(\boldsymbol Y)]
\]
defines a Lie bracket on $\fg$.
A sufficient condition is the modified Yang--Baxter equation
\begin{equation}\label{MYB}
 [R(\boldsymbol X),R(\boldsymbol Y)]-R([\boldsymbol X,\boldsymbol Y]_R)+[\boldsymbol X,\boldsymbol Y]=0,
 \qquad \boldsymbol X,\boldsymbol Y\in\fg.
\end{equation}
Given $R$, we define a linear bracket on functionals on $\fg$ by
\begin{equation}\label{linear}
 \{f,g\}_1(\boldsymbol A)
 =\frac12\bigl(
   \langle[\boldsymbol A,df],R(dg)\rangle
   -\langle[\boldsymbol A,dg],R(df)\rangle
 \bigr).
\end{equation}

To define a quadratic bracket associated with $R$, suppose that $R$ admits two decompositions
\[
 R=A_1+S_1=A_2+S_2,
\]
where the linear maps $A_i,S_i:\fg\to\fg$ satisfy
\[
 A_1^*=-A_1,\qquad
 A_2^*=-A_2,\qquad
 S_1^*=S_2.
\]
These maps determine the quadratic bracket
\begin{align}
 \{f,g\}_2(\boldsymbol A)
 =\frac12&\bigl(
\langle A_1(df\boldsymbol A),dgA\rangle
   -\langle A_2(\boldsymbol A\,df),\boldsymbol A\,dg\rangle\notag\\
 &+\langle S_1(\boldsymbol A\,df),dg\boldsymbol A\rangle
   -\langle S_2(df\boldsymbol A),\boldsymbol A\,dg\rangle
 \bigr).
 \label{quadratic}
\end{align}
The following theorem gives sufficient conditions for
these brackets to be Poisson.

\begin{thm}[\cite{Oevel-quad,Suris-quad}]
\label{thm:twopoisson}
\quad
\begin{enumerate}
 \item
 If $R$ is an $R$-matrix, then the linear bracket
 \eqref{linear} is a Poisson bracket.

 \item
 Suppose that
 $R=A_1+S_1=A_2+S_2$ satisfies \eqref{MYB}, with $A_i^*=-A_i$ and $S_1^*=S_2$.
 If, for all $\boldsymbol X,\boldsymbol Y\in\fg$,
 \begin{align}
  S_1([A_2(\boldsymbol X),\boldsymbol Y]+[\boldsymbol X,A_2(\boldsymbol Y)])
   &=[S_1(\boldsymbol X),S_1(\boldsymbol Y)],\label{s1-a2}\\
  S_2([A_1(\boldsymbol X),\boldsymbol Y]+[\boldsymbol X,A_1(\boldsymbol Y)])
   &=[S_2(\boldsymbol X),S_2(\boldsymbol Y)],\label{s2-a1}
 \end{align}
 then the quadratic bracket \eqref{quadratic}
 is a Poisson bracket compatible with
 \eqref{linear}.
\end{enumerate}
\end{thm}

Using the inner product on $\fg$, we can write the brackets
\eqref{linear} and \eqref{quadratic} as
\[
 \{f,g\}_i(\boldsymbol A)=\langle df,P_i(\boldsymbol A)dg\rangle,
 \qquad i=1,2,
\]
where $P_i(\boldsymbol A):T_{\boldsymbol A}^*\fg\to T_{\boldsymbol A}\fg$ are given by
\begin{align}
 P_1(\boldsymbol A)\boldsymbol X
 ={}&\frac12\bigl(
   [R(\boldsymbol X),\boldsymbol A]+R^*([\boldsymbol X,\boldsymbol A])
 \bigr),
 \label{general-linear-tensor}\\
 P_2(\boldsymbol A)\boldsymbol X
 ={}&\frac12\bigl(
   A_2(\boldsymbol A\boldsymbol X)\boldsymbol A-\boldsymbol AA_1(\boldsymbol X\boldsymbol A)
   +S_2(\boldsymbol X\boldsymbol A)\boldsymbol A-\boldsymbol AS_1(\boldsymbol A\boldsymbol X)
 \bigr).
 \label{general-quadratic-tensor}
\end{align}
Under the corresponding hypotheses of
Theorem~\ref{thm:twopoisson}, these are the linear
and quadratic Poisson tensors, respectively.

\section{Hamiltonian structures for the modified Toda hierarchy}
We construct compatible linear and quadratic Poisson
tensors for the mToda hierarchy using a coupled
$R$-matrix and Suris's generalized quadratic construction.
We then identify the corresponding Hamiltonians and
establish bi-Hamiltonian representations for two
time flows of mToda hierarchy.
\subsection{The modified Toda   hierarchy and the $R$-matrix}
We recall the Lax formulation of the modified Toda hierarchy \cite{Rui2024}.
Let $\bm{x}=(\bm{x}^{(1)},\bm{x}^{(2)})$ denote the two sets of time
variables, where $\bm{x}^{(a)}=(x_1^{(a)},x_2^{(a)},\ldots)$ for
$a=1,2$. Consider the Lax operators
\begin{equation}\label{L1L2}
 L_1=\sum_{m=-1}^{\infty}u_m^{(1)}\Lambda^{-m}\in\mathcal F(\Delta),
 \qquad
 L_2=\sum_{m=-1}^{\infty}u_m^{(2)}\Lambda^{m}\in\mathcal F(\Delta^*),
\end{equation}
whose coefficients $u_m^{(a)}=u_m^{(a)}(s,\bm{x})$ depend on the
lattice variable $s$ and the times $\bm{x}$.
The modified Toda hierarchy is defined by the following Lax equations
for $k\geq1$:
\begin{align}
 \frac{\pa L_1}{\pa x_k^{(1)}}
 &=[(L_1^k)_{\Delta,\geq1},L_1],
 &
 \frac{\pa L_1}{\pa x_k^{(2)}}
 &=[(L_2^k)_{\Delta^*,\geq1},L_1], \label{laxeqL1}\\
 \frac{\pa L_2}{\pa x_k^{(1)}}
 &=[(L_1^k)_{\Delta,\geq1},L_2],
 &
 \frac{\pa L_2}{\pa x_k^{(2)}}
 &=[(L_2^k)_{\Delta^*,\geq1},L_2]. \label{laxeqL2}
\end{align}

 Consider linear map $R : \fg \rightarrow \fg$ of the form
\begin{align}
R(X,\hat{X})=(aX_{\Delta,\geq1}+bX_{\Delta,\leq0}+c\hat{X}_{\Delta^*,\geq1},d\hat{X}_{\Delta^*,\geq1}+e\hat{X}_{\Delta^*,\leq0}+fX_{\Delta,\geq1})\label{Rabcd}
\end{align}
where $a,b,c,d,e,f\in\C$.
\begin{prp}\label{prp:Rabcd}
The map $R$ defined in \eqref{Rabcd} satisfies the modified Yang-Baxter
equation \eqref{MYB} if and only if $a,b,c,d,e,f$ satisfy the following conditions
\begin{align*}
&a^2=b^2=d^2=e^2=1,\quad c(b-a+f)=c(d-e-c)=c(d+e)=0\\
& f(a-b-f)=f( e-d+c)=f(a+b)=0.
\end{align*}
\end{prp}
\begin{prf}The proposition can be proven by using Corollary \ref{cor:relation} and a similar approach to that employed in  Proposition 3.1 in \cite{Hamil2bkp-2toda}.
\end{prf}

Proposition~\ref{prp:Rabcd} allows the choice
$(a,b,c,d,e,f)=(1,-1,-2,-1,1,2)$, then
\begin{align*}
 R(X,\widehat X)=\Bigl(
 &X_{\Delta,\geq1}-X_{\Delta,\leq0}
      -2\widehat X_{\Delta^*,\geq1},-\widehat X_{\Delta^*,\geq1}
      +\widehat X_{\Delta^*,\leq0}
      +2X_{\Delta,\geq1}\Bigr).
\end{align*}
By Lemma~\ref{lemma:relation}, this is equivalently
\begin{align}
 R(X,\widehat X)=\Bigl(
 &D(X)-X_0-2\widehat X_{\Lambda,<0}
      -2\alpha(X)+2\beta(\widehat X),\notag\\
 &D(\widehat X)+\widehat X_0+2X_{\Lambda,>0}
      -2\alpha(X)+2\beta(\widehat X)\Bigr).
 \label{mth:R-expanded}
\end{align}

For $\boldsymbol X=(X,\widehat X)\in\fg$, set
\[
 s_{\boldsymbol X}=X_0+\widehat X_0.
\]
\begin{lem}\label{mth:R-adjoint}
The adjoint of \eqref{mth:R-expanded} is
\begin{align}
 R^*(X,\widehat X)=\Bigl(
 &-D(X)-X_0+2\widehat X_{\Lambda,<0}
      -2\Delta^{-1}s_{\boldsymbol X},\notag\\
 &-D(\widehat X)+\widehat X_0-2X_{\Lambda,>0}
      +2(\Delta^*)^{-1}s_{\boldsymbol X}\Bigr).
 \label{mth:R-adjoint-formula}
\end{align}
\end{lem}
\begin{prf}
The projection identities and the adjoint formulas in
Lemma~\ref{mth:basic-adjoints} give
\begin{align*}
 \langle R\boldsymbol X,\boldsymbol Y\rangle
 ={}&\big\langle X\bigl(-D(Y)-Y_0
       +2\widehat Y_{\Lambda,<0}
       -2\Delta^{-1}s_{\boldsymbol Y}\bigr)\big\rangle\\
 &+\big\langle\widehat X\bigl(-D(\widehat Y)
       +\widehat Y_0-2Y_{\Lambda,>0}
       +2(\Delta^*)^{-1}s_{\boldsymbol Y}\bigr)\big\rangle.
\end{align*}
This proves \eqref{mth:R-adjoint-formula}.
\end{prf}

For positive integers $N,M$, the pair
\[
 \mathbf A=(A,\widehat A)=(L_1^N,L_2^M)
\]
belongs to the space
\[
 \mathcal U_{N,M}
 =\mathcal F(\Delta)_{\Lambda,\leq N}
  \times\mathcal F(\Delta^*)_{\Lambda,\geq -M}.
\]
The leading coefficients of $A$ and $\widehat A$ are allowed to vary.
Thus the tangent space is
\[
 T_{\mathbf A}\mathcal U_{N,M}
 =\mathcal F(\Delta)_{\Lambda,\leq N}
  \times\mathcal F(\Delta^*)_{\Lambda,\geq -M}.
\]
Using the bilinear form on $\fg$, we identify the cotangent space as
\[
 T_{\mathbf A}^*\mathcal U_{N,M}
 \cong\mathcal F(\Delta)_{\Lambda,\geq -N}
      \times\mathcal F(\Delta^*)_{\Lambda,\leq M}.
\]

\subsection{The linear Poisson structure}

The $R$-matrix \eqref{mth:R-expanded} induces the following
linear Poisson structure on $\mathcal U_{N,M}$.

\begin{thm}\label{mth:linear-tensor}
For functionals $F,G$ on $\mathcal U_{N,M}$, the linear Poisson bracket is given by
\[
 \{F,G\}_1(\mathbf A)
 =\left\langle\frac{\delta F}{\delta\mathbf A},
 P_1(\mathbf A)\frac{\delta G}{\delta\mathbf A}\right\rangle,\quad \mathbf A=(A,\widehat A)
\]
where the Poisson tensor $ P_1(\mathbf A): T_{\mathbf A}^*\mathcal U_{N,M}\rightarrow  T_{\mathbf A}\mathcal U_{N,M}$ is explicitly defined by
\begin{align}
 P_1(\mathbf A)(X,\widehat X)=\Bigl(
 &[X,A]_{\Lambda,<0}-[X_{\Lambda,\leq0},A]
       -[\widehat X_{\Lambda,<0},A]\notag\\
 &-[\alpha(X)-\beta(\widehat X),A]
       +[\widehat X,\widehat A]_{\Lambda,<0}
       -\Delta^{-1}c,\notag\\
 &[\widehat X_{\Lambda,\geq0},\widehat A]
       -[\widehat X,\widehat A]_{\Lambda,>0}
       +[X_{\Lambda,>0},\widehat A]\notag\\
 &-[\alpha(X)-\beta(\widehat X),\widehat A]
       -[X,A]_{\Lambda,>0}
       +(\Delta^*)^{-1}c\Bigr),
 \label{mth:linear-formula}
\end{align}
where
$
 c=[X,A]_{0}
    +[\widehat X,\widehat A]_{0}.
$
\end{thm}

\begin{prf}
Since $R$ satisfies \eqref{MYB}, it is an $R$-matrix.
By Theorem~\ref{thm:twopoisson}, the corresponding linear bracket
is Poisson. To compute this tensor, substitute \eqref{mth:R-expanded} and
\eqref{mth:R-adjoint-formula} into \eqref{general-linear-tensor}.
Using
\[
 D(U)-U_0=U-2U_{\Lambda,\leq0},\qquad
 D(U)+U_0=2U_{\Lambda,\geq0}-U,
\]
we obtain
\begin{align*}
 \frac12\bigl([D(X)-X_0,A]-D([X,A])-[X,A]_0\bigr)
 &=[X,A]_{\Lambda,<0}-[X_{\Lambda,\leq0},A],\\
 \frac12\bigl([D(\widehat X)+\widehat X_0,\widehat A]
       -D([\widehat X,\widehat A])+[\widehat X,\widehat A]_0\bigr)
 &=[\widehat X_{\Lambda,\geq0},\widehat A]
       -[\widehat X,\widehat A]_{\Lambda,>0}.
\end{align*}
Combining these identities with the remaining terms gives
\eqref{mth:linear-formula}.  By \eqref{mth:linear-formula}, the first component of
$P_1(\mathbf A)\boldsymbol X$ has upper order at most $N$, and the
second has lower order at least $-M$. Hence $P_1$ restricts to a
Poisson tensor on $\mathcal U_{N,M}$.
\end{prf}

\subsection{The quadratic Poisson structure}

For $\boldsymbol X=(X,\widehat X)$, define
\begin{align}
 A_1\boldsymbol X=\Bigl(
 &D(X)-2\widehat X_{\Lambda,<0}
       -\rho(s_{\boldsymbol X})+\widehat X_0
       -2\alpha(X)+2\beta(\widehat X)
       +2\Delta^{-1}s_{\boldsymbol X},\notag\\
 &D(\widehat X)+2X_{\Lambda,>0}
       -\rho(s_{\boldsymbol X})-X_0
       -2\alpha(X)+2\beta(\widehat X)
       -2(\Delta^*)^{-1}s_{\boldsymbol X}\Bigr),
 \label{mth:A1}\\
 A_2\boldsymbol X=\Bigl(
 &D(X)-2\widehat X_{\Lambda,<0}
       +\rho(s_{\boldsymbol X})-\widehat X_0,D(\widehat X)+2X_{\Lambda,>0}
       +\rho(s_{\boldsymbol X})+X_0\Bigr),
 \label{mth:A2}\\
 S_1\boldsymbol X=\Bigl(
 &\rho(s_{\boldsymbol X})-s_{\boldsymbol X}
       -2\Delta^{-1}s_{\boldsymbol X},\rho(s_{\boldsymbol X})+s_{\boldsymbol X}
       +2(\Delta^*)^{-1}s_{\boldsymbol X}\Bigr),
 \label{mth:S1}\\
 S_2\boldsymbol X=\Bigl(
 &-X_0+\widehat X_0-\rho(s_{\boldsymbol X})
       -2\alpha(X)+2\beta(\widehat X),\notag\\
 &-X_0+\widehat X_0-\rho(s_{\boldsymbol X})
       -2\alpha(X)+2\beta(\widehat X)\Bigr).
 \label{mth:S2}
\end{align}
By Lemma \ref{mth:rho-conjugation-lemma}, $S_1$ has the equivalent expressions
\begin{equation}\label{S1}
 \begin{aligned}
S_1\boldsymbol X=\Bigl( \Delta^{-1}\cdot
   \Lambda\bigl(\rho(s_{\boldsymbol X})-s_{\boldsymbol X}\bigr)\cdot
   \Delta,\quad
 (\Delta^*)^{-1}\cdot
   \Lambda^{-1}\bigl(\rho(s_{\boldsymbol X})+s_{\boldsymbol X}\bigr)\cdot
   \Delta^*.\Bigr)
 \end{aligned}
\end{equation}

\begin{lem}\label{mth:decomposition-lemma}
The maps \eqref{mth:A1}--\eqref{mth:S2} satisfy
\begin{equation}\label{mth:decomposition}
 R=A_1+S_1=A_2+S_2,\qquad
 A_i^*=-A_i\quad(i=1,2),\qquad S_1^*=S_2.
\end{equation}
\end{lem}
\begin{prf}
Adding the definitions componentwise gives both decompositions of $R$.
For $\boldsymbol Y=(Y,\widehat Y)$,
Lemma~\ref{mth:basic-adjoints} gives
\begin{align*}
 \langle S_1\boldsymbol X,\boldsymbol Y\rangle
 &=\big\langle\rho(s_{\boldsymbol X})s_{\boldsymbol Y}
    +s_{\boldsymbol X}(-Y_0+\widehat Y_0
          -2\alpha(Y)+2\beta(\widehat Y))\big\rangle\\
 &=\big\langle s_{\boldsymbol X}
   (-\rho(s_{\boldsymbol Y})-Y_0+\widehat Y_0
          -2\alpha(Y)+2\beta(\widehat Y))\big\rangle\\
 &=\langle\boldsymbol X,S_2\boldsymbol Y\rangle.
\end{align*}
Thus $S_1^*=S_2$. Next,
\begin{align*}
 \langle A_2\boldsymbol X,\boldsymbol Y\rangle
 ={}&\big\langle D(X)Y+D(\widehat X)\widehat Y
       -2\widehat X_{\Lambda,<0}Y
       +2X_{\Lambda,>0}\widehat Y\big\rangle\\
 &+\big\langle\rho(s_{\boldsymbol X})s_{\boldsymbol Y}
       +X_0\widehat Y_0-\widehat X_0Y_0\big\rangle.
\end{align*}
By \eqref{mth:projection-adjoints}, $D^*=-D$, and $\rho^*=-\rho$,
the expression changes sign when $\boldsymbol X$ and $\boldsymbol Y$
are interchanged. Hence $A_2^*=-A_2$. Finally, direct addition gives
\begin{align*}
 (A_1+A_2)\boldsymbol X=\Bigl(
 &2D(X)-4\widehat X_{\Lambda,<0}
       -2\alpha(X)+2\beta(\widehat X)
       +2\Delta^{-1}s_{\boldsymbol X},\\
 &2D(\widehat X)+4X_{\Lambda,>0}
       -2\alpha(X)+2\beta(\widehat X)
       -2(\Delta^*)^{-1}s_{\boldsymbol X}\Bigr)
 =(R-R^*)\boldsymbol X.
\end{align*}
It follows that
$A_1^*=R^*-S_2=R^*-R+A_2=-A_1$.
\end{prf}

For $\epsilon\in\{1,-1\}$, define
\[
 \mathcal T_\epsilon(X,\widehat X)
 =\Bigl(
 D(X)-2\widehat X_{\Lambda,<0}
       +\epsilon\rho(s_{\boldsymbol X})-\widehat X_0,\,
 D(\widehat X)+2X_{\Lambda,>0}
       +\epsilon\rho(s_{\boldsymbol X})+X_0
 \Bigr).
\]
Then $A_2=\mathcal T_1$.

Define an automorphism $\Phi\colon\fg\to\fg$ of the Lie algebra
$\fg=\mathcal F(\Delta)\times\mathcal F(\Delta^*)$ by
\[
 \Phi(X,\widehat X)
 =\Bigl(
   \Delta\cdot X\cdot\Delta^{-1},\,
   \Lambda\cdot\Delta^*\cdot\widehat X
       \cdot(\Delta^*)^{-1}\cdot\Lambda^{-1}
  \Bigr).
\]
The following lemma describes the relation between $A_1$ and $\mathcal T_{-1}$.

\begin{lem}\label{mth:conjugation-lemma}
For $\boldsymbol X=(X,\widehat X)\in\fg$, the sum of the
$\Lambda^0$-coefficients of the two components of $\Phi\boldsymbol X$ is
\begin{equation}
 s_{\Phi\boldsymbol X}=s_{\boldsymbol X}
   +(\Lambda-1)\bigl(X_0+\alpha(X)-\beta(\widehat X)\bigr).
 \label{mth:conjugated-residue}
\end{equation}
Moreover, $\Phi$ intertwines $A_1$ and $\mathcal T_{-1}$, that is,
\begin{equation}\label{mth:conjugated-map}
 \Phi(A_1\boldsymbol X)=\mathcal T_{-1}(\Phi\boldsymbol X).
\end{equation}
\end{lem}
\begin{prf}
By \eqref{mth:delta-product} and the expansions in
\eqref{lambda-delta}, we have
\[
 \begin{aligned}
 \bigl((\Phi\boldsymbol X)_1\bigr)_0
 =\Lambda(X_0)+\Delta\bigl(\alpha(X)\bigr),\quad
 \bigl((\Phi\boldsymbol X)_2\bigr)_0
 =\widehat X_0-\Delta\bigl(\beta(\widehat X)\bigr).
 \end{aligned}
\]
Adding these identities proves
\eqref{mth:conjugated-residue}.
By \eqref{mth:rho-difference}, it also follows that
\begin{equation}\label{mth:phi-rho}
 \rho(s_{\Phi\boldsymbol X})
 =\rho(s_{\boldsymbol X})
  +(\Lambda+1)\bigl(X_0+\alpha(X)-\beta(\widehat X)\bigr).
\end{equation}

To verify \eqref{mth:conjugated-map}, observe that each of the operators
$X_{\Lambda,>0}-\alpha(X)$ and
$\widehat X_{\Lambda,<0}-\beta(\widehat X)$ has the form
$C\cdot\Delta$ for some finite Laurent operator $C$. For such an
operator, cancellation of the right factor gives
\begin{align*}
 \Delta\cdot(C\cdot\Delta)\cdot\Delta^{-1}
 &=\Delta\cdot C,\\
 (\Lambda\cdot\Delta^*)\cdot(C\cdot\Delta)
 \cdot(\Delta^*)^{-1}\cdot\Lambda^{-1}
 &=-(\Lambda\cdot\Delta^*)\cdot C=\Delta\cdot C,
\end{align*}
where the second equality uses $\Delta=-\Lambda\cdot\Delta^*$.

For $X_{\Lambda,>0}-\alpha(X)$, the conjugate contains only
nonnegative powers of $\Lambda$ and has constant term $-\alpha(X)$.
For $\widehat X_{\Lambda,<0}-\beta(\widehat X)$, it contains only
nonpositive powers and has constant term $-\Lambda(\beta(\widehat X))$.
Taking the positive and negative parts, respectively, gives
\begin{align*}
 \Delta\cdot\bigl(X_{\Lambda,>0}-\alpha(X)\bigr)\cdot\Delta^{-1}
 &=\bigl((\Phi\boldsymbol X)_1\bigr)_{\Lambda,>0}-\alpha(X),\\
 \Lambda\cdot\Delta^*\cdot
 \bigl(\widehat X_{\Lambda,<0}-\beta(\widehat X)\bigr)
 \cdot(\Delta^*)^{-1}\cdot\Lambda^{-1}
 &=\bigl((\Phi\boldsymbol X)_2\bigr)_{\Lambda,<0}
   -\Lambda\bigl(\beta(\widehat X)\bigr).
\end{align*}

Moreover, \eqref{S1} gives
\[
 \Phi(S_1\boldsymbol X)
 =\Bigl(
   \Lambda\bigl(\rho(s_{\boldsymbol X})-s_{\boldsymbol X}\bigr),
   \rho(s_{\boldsymbol X})+s_{\boldsymbol X}
  \Bigr).
\]
Since $A_1=R-S_1$, we have
\[
 \begin{aligned}
 (A_1\boldsymbol X)_1
 ={}&2\bigl(X_{\Lambda,>0}-\alpha(X)\bigr)-X
     -2\bigl(\widehat X_{\Lambda,<0}-\beta(\widehat X)\bigr)
     -(S_1\boldsymbol X)_1,\\
 (A_1\boldsymbol X)_2
 ={}&2\bigl(X_{\Lambda,>0}-\alpha(X)\bigr)+\widehat X
     -2\bigl(\widehat X_{\Lambda,<0}-\beta(\widehat X)\bigr)
     -(S_1\boldsymbol X)_2.
 \end{aligned}
\]
Applying $\Phi$ to the first component gives
\begin{align*}
 {}&(\Phi(A_1\boldsymbol X))_1\\
{}&=2\Bigl(
      \bigl((\Phi\boldsymbol X)_1\bigr)_{\Lambda,>0}
      -\alpha(X)
     \Bigr)-2\Bigl(
      \bigl((\Phi\boldsymbol X)_2\bigr)_{\Lambda,<0}
      -\Lambda\bigl(\beta(\widehat X)\bigr)
     \Bigr)-(\Phi\boldsymbol X)_1-\Lambda\bigl(\rho(s_{\boldsymbol X})-s_{\boldsymbol X}\bigr)\\
{}& =D\bigl((\Phi\boldsymbol X)_1\bigr)
      -2\bigl((\Phi\boldsymbol X)_2\bigr)_{\Lambda,<0}
      -\bigl((\Phi\boldsymbol X)_1\bigr)_0-2\alpha(X)+2\Lambda\bigl(\beta(\widehat X)\bigr)
      -\Lambda\bigl(\rho(s_{\boldsymbol X})-s_{\boldsymbol X}\bigr).
\end{align*}
Using
$\Lambda(\rho(s_{\boldsymbol X}))
=\rho(s_{\boldsymbol X})+(\Lambda+1)(s_{\boldsymbol X})$ and \eqref{mth:phi-rho},
the coefficient functions combine as
\begin{align*}
 &-\bigl((\Phi\boldsymbol X)_1\bigr)_0
      -2\alpha(X)+2\Lambda\bigl(\beta(\widehat X)\bigr)
      -\Lambda\bigl(\rho(s_{\boldsymbol X})-s_{\boldsymbol X}\bigr)\\
 &\quad
 =-\widehat X_0+(\Lambda-1)\bigl(\beta(\widehat X)\bigr)
      -\rho(s_{\boldsymbol X})
      -(\Lambda+1)\bigl(X_0+\alpha(X)-\beta(\widehat X)\bigr)\\
 &\quad
 =-\bigl((\Phi\boldsymbol X)_2\bigr)_0
      -\rho(s_{\Phi\boldsymbol X}),
\end{align*}
where the last equality follows from
\eqref{mth:phi-rho}. Consequently,
\[
 \begin{aligned}
 (\Phi(A_1\boldsymbol X))_1
 ={}&D\bigl((\Phi\boldsymbol X)_1\bigr)
      -2\bigl((\Phi\boldsymbol X)_2\bigr)_{\Lambda,<0}-\bigl((\Phi\boldsymbol X)_2\bigr)_0
      -\rho(s_{\Phi\boldsymbol X}).
 \end{aligned}
\]
The same calculation in the second component yields
\[
 \begin{aligned}
 (\Phi(A_1\boldsymbol X))_2
 ={}&D\bigl((\Phi\boldsymbol X)_2\bigr)
      +2\bigl((\Phi\boldsymbol X)_1\bigr)_{\Lambda,>0}+\bigl((\Phi\boldsymbol X)_1\bigr)_0
      -\rho(s_{\Phi\boldsymbol X}).
 \end{aligned}
\]
These are precisely the two components of
$\mathcal T_{-1}(\Phi\boldsymbol X)$, proving
\eqref{mth:conjugated-map}.
\end{prf}

\begin{lem}\label{mth:homomorphisms}
For $\boldsymbol X,\boldsymbol Y\in\mathfrak g$,
\begin{align}
 S_1([A_2\boldsymbol X,\boldsymbol Y]
       +[\boldsymbol X,A_2\boldsymbol Y])
 &=[S_1\boldsymbol X,S_1\boldsymbol Y],
 \label{mth:hom1}\\
 S_2([A_1\boldsymbol X,\boldsymbol Y]
       +[\boldsymbol X,A_1\boldsymbol Y])
 &=[S_2\boldsymbol X,S_2\boldsymbol Y].
 \label{mth:hom2}
\end{align}
\end{lem}
\begin{prf}
Since only opposite powers of $\Lambda$ contribute to the zeroth
coefficient and $D$ acts on them with opposite signs, we have
\[
 \bigl([D(X),Y]+[X,D(Y)]\bigr)_0=0.
\]
The same identity holds for $\widehat X,\widehat Y$.
Moreover, $[h,X]_0=0$ for any coefficient function $h$.
 Substituting the definition of
$\mathcal T_\epsilon$ therefore yields
\begin{align*}
 &s_{[\mathcal T_\epsilon\boldsymbol X,\boldsymbol Y]
       +[\boldsymbol X,\mathcal T_\epsilon\boldsymbol Y]}=2\Bigl(
 [X_{\Lambda,>0},\widehat Y]
 +[\widehat X,Y_{\Lambda,>0}]
 -[\widehat X_{\Lambda,<0},Y]
 -[X,\widehat Y_{\Lambda,<0}]
 \Bigr)_{\Lambda,[0]}.
\end{align*}
Since
\[
 [X_{\Lambda,>0},\widehat Y]_0=[X,\widehat Y_{\Lambda,<0}]_0,
 \qquad
 [\widehat X,Y_{\Lambda,>0}]_0=[\widehat X_{\Lambda,<0},Y]_0,
\]
the terms cancel in pairs. Thus, for $\epsilon\in\{1,-1\}$,
\begin{equation}\label{mth:double-residue}
 s_{[\mathcal T_\epsilon\boldsymbol X,\boldsymbol Y]
       +[\boldsymbol X,\mathcal T_\epsilon\boldsymbol Y]}=0.
\end{equation}

We first prove \eqref{mth:hom1}.
Since $A_2=\mathcal T_1$, equation
\eqref{mth:double-residue} and the definition of $S_1$
give
\[
 S_1([A_2\boldsymbol X,\boldsymbol Y]
       +[\boldsymbol X,A_2\boldsymbol Y])=0.
\]
By \eqref{S1}, the corresponding components of
$S_1\boldsymbol X$ and $S_1\boldsymbol Y$ are obtained
from coefficient functions by the same conjugation.
Since coefficient functions commute and conjugation
preserves commutators,
\[
 [S_1\boldsymbol X,S_1\boldsymbol Y]=0.
\]
This proves \eqref{mth:hom1}.

To prove \eqref{mth:hom2}, put
\[
 \boldsymbol B=(B,\widehat B)
 =[A_1\boldsymbol X,\boldsymbol Y]
       +[\boldsymbol X,A_1\boldsymbol Y].
\]
It follows from Lemma~\ref{mth:conjugation-lemma} that
\[
 \Phi\boldsymbol B
 =[\mathcal T_{-1}(\Phi\boldsymbol X),\Phi\boldsymbol Y]
  +[\Phi\boldsymbol X,\mathcal T_{-1}(\Phi\boldsymbol Y)].
\]
Applying \eqref{mth:double-residue} with $\epsilon=-1$
gives
$
 s_{\Phi\boldsymbol B}=0.
$

By \eqref{mth:conjugated-residue} and \eqref{mth:phi-rho},  we obtain, for $i=1,2$,
\begin{align*}
 (S_2\boldsymbol B)_i
 &=-B_0+\widehat B_0-\rho(s_{\boldsymbol B})
       -2\alpha(B)+2\beta(\widehat B)\\
 &=s_{\boldsymbol B}-\rho(s_{\boldsymbol B})
       -2\bigl(B_0+\alpha(B)-\beta(\widehat B)\bigr)\\
 &=s_{\Phi\boldsymbol B}-\rho(s_{\Phi\boldsymbol B})=0.
\end{align*}
Finally, the components of $S_2\boldsymbol X$ and
$S_2\boldsymbol Y$ are coefficient functions, so
\[
 [S_2\boldsymbol X,S_2\boldsymbol Y]=0.
\]
This proves \eqref{mth:hom2}.
\end{prf}

\begin{thm}\label{mth:second-tensor}
For functionals $F,G$ on $\mathcal U_{N,M}$, the quadratic Poisson bracket is given by
\[
 \{F,G\}_2(\mathbf A)
 =\left\langle\frac{\delta F}{\delta\mathbf A},
       P_2(\mathbf A)\frac{\delta G}{\delta\mathbf A}\right\rangle,
\]
and compatible with $\{\cdot,\cdot\}_1$.
Moreover, the quadratic Poisson tensor $ P_2(\mathbf A): T_{\mathbf A}^*\mathcal U_{N,M}\rightarrow  T_{\mathbf A}\mathcal U_{N,M}$ is explicitly defined by
\begin{align}
 P_2(\mathbf A)(X,\widehat X)=\Bigl(\;
 &(AX)_{\Lambda,>0}A-A(XA)_{\Lambda,>0}
   -(\widehat A\widehat X)_{\Lambda,<0}A\notag\\
 &+A(\widehat X\widehat A)_{\Lambda,<0}
   +[A,\alpha(XA)-\beta(\widehat X\widehat A)]
   +\tfrac12[[\widehat X,\widehat A]_0,A]\notag\\
 &-\tfrac12\bigl([X,A]_0A+A[X,A]_0\bigr)
   -A\Delta^{-1}c-\tfrac12[\rho(c),A],
\nonumber\\[2pt]
 &(AX)_{\Lambda,>0}\widehat A
   -\widehat A(XA)_{\Lambda,>0}
   -(\widehat A\widehat X)_{\Lambda,<0}\widehat A\notag\\
 &+\widehat A(\widehat X\widehat A)_{\Lambda,<0}
   +[\widehat A,\alpha(XA)-\beta(\widehat X\widehat A)]
   -\tfrac12[[X,A]_0,\widehat A]\notag\\
 &+\tfrac12\bigl([\widehat X,\widehat A]_0\widehat A
                 +\widehat A[\widehat X,\widehat A]_0\bigr)
   +\widehat A(\Delta^*)^{-1}c
   -\tfrac12[\rho(c),\widehat A]\;\Bigr).
 \label{mth:second-second}
\end{align}
where $\mathbf A=(A,\widehat A)\in \mathcal U_{N,M}
$ and $c=[X,A]_{0}
    +[\widehat X,\widehat A]_{0}$. \end{thm}
\begin{prf}
Lemmas~\ref{mth:decomposition-lemma} and~\ref{mth:homomorphisms}
verify the hypotheses of Theorem~\ref{thm:twopoisson}(2).
Hence the quadratic Poisson tensor
\[
 P_2(\mathbf A)\boldsymbol X
 =\frac12\Bigl(
 A_2(\mathbf A\boldsymbol X)\mathbf A
 -\mathbf A A_1(\boldsymbol X\mathbf A)
 +S_2(\boldsymbol X\mathbf A)\mathbf A
 -\mathbf A S_1(\mathbf A\boldsymbol X)\Bigr)
\]
is compatible with $P_1$. Substituting the formulas for
$A_1,A_2,S_1,S_2$ gives \eqref{mth:second-second}.

Since
\[
 (AX)_{\Lambda,>0}A-A(XA)_{\Lambda,>0}
 =A(XA)_{\Lambda,\leq0}-(AX)_{\Lambda,\leq0}A,
\]
these terms have upper order at most $N$, as do the remaining terms
in the first component. Similarly, using the complementary projection
$(\,\cdot\,)_{\Lambda,\geq0}$ in the second component gives lower
order at least $-M$. Thus $P_2$ restricts to a Poisson tensor on
$\mathcal U_{N,M}$.
\end{prf}

\subsection{The Hamiltonian representations}

For $k\geq1$, write $A^{k/N}=L_1^k$ and $\widehat A^{k/M}=L_2^k$,
and define the Hamiltonians
\begin{equation}\label{mth:Hamiltonians}
 H_k^{(1)}=\frac{N}{k}\langle A^{k/N}\rangle,
 \qquad
 H_k^{(2)}=-\frac{M}{k}\langle\widehat A^{k/M}\rangle.
\end{equation}

\begin{thm}\label{mth:bihamiltonian}
The two families of flows of the modified Toda hierarchy admit the
following bi-Hamiltonian representations:
\begin{align}
 \frac{\partial\mathbf A}{\partial x_k^{(1)}}
 &=P_2(\mathbf A)\frac{\delta H_k^{(1)}}{\delta\mathbf A}
  =P_1(\mathbf A)\frac{\delta H_{k+N}^{(1)}}{\delta\mathbf A},
 \label{mth:first-hamiltonian-flow}\\
 \frac{\partial\mathbf A}{\partial x_k^{(2)}}
 &=P_2(\mathbf A)\frac{\delta H_k^{(2)}}{\delta\mathbf A}
  =P_1(\mathbf A)\frac{\delta H_{k+M}^{(2)}}{\delta\mathbf A}.
 \label{mth:second-hamiltonian-flow}
\end{align}
\end{thm}
\begin{prf}
Since $H_k^{(1)}=\frac{N}{k}\langle L_1^k\rangle$, we have
\[
 \delta H_k^{(1)}
 =\frac{N}{k}\sum_{j=0}^{k-1}
   \langle L_1^j(\delta L_1)L_1^{k-1-j}\rangle
 =N\langle L_1^{k-1}\delta L_1\rangle.
\]
On the other hand,
\[
 \delta A=\sum_{j=0}^{N-1}L_1^j(\delta L_1)L_1^{N-1-j}.
\]
Multiplying by $L_1^{k-N}$ and using the same identity, we obtain
\[
 \langle L_1^{k-N}\delta A\rangle
 =N\langle L_1^{k-1}\delta L_1\rangle
 =\delta H_k^{(1)}.
\]
Thus $\delta H_k^{(1)}=\langle A^{k/N-1}\delta A\rangle$.
Similarly, varying $\widehat A=L_2^M$ yields
$\delta H_k^{(2)}
=-\langle\widehat A^{k/M-1}\delta\widehat A\rangle$.
Hence the variational gradients are represented by
\[
 \frac{\delta H_k^{(1)}}{\delta\mathbf A}
 =(A^{k/N-1},0),\qquad
 \frac{\delta H_k^{(2)}}{\delta\mathbf A}
 =(0,-\widehat A^{k/M-1}).
\]

For $[\boldsymbol X,\mathbf A]=0$, the tensor formulas
and the two decompositions of $R$ give
\[
 P_1(\mathbf A)\boldsymbol X
 =\tfrac12[R\boldsymbol X,\mathbf A],\qquad
 P_2(\mathbf A)\boldsymbol X
 =\tfrac12[R(\mathbf A\boldsymbol X),\mathbf A].
\]
Substituting the gradients gives
\begin{align*}
 P_2(\mathbf A)\frac{\delta H_k^{(1)}}{\delta\mathbf A}
 &=P_1(\mathbf A)\frac{\delta H_{k+N}^{(1)}}{\delta\mathbf A}
 =\tfrac12[R(A^{k/N},0),\mathbf A],\\
 P_2(\mathbf A)\frac{\delta H_k^{(2)}}{\delta\mathbf A}
 &=P_1(\mathbf A)\frac{\delta H_{k+M}^{(2)}}{\delta\mathbf A}
 =\tfrac12[R(0,-\widehat A^{k/M}),\mathbf A].
\end{align*}
By \eqref{mth:R-expanded}, we have
\begin{align*}
 \tfrac12 R(A^{k/N},0)
 &=\Bigl((L_1^k)_{\Delta,\geq1}-\tfrac12 L_1^k,\,
          (L_1^k)_{\Delta,\geq1}\Bigr),\\
 \tfrac12 R(0,-\widehat A^{k/M})
 &=\Bigl((L_2^k)_{\Delta^*,\geq1},\,
          (L_2^k)_{\Delta^*,\geq1}-\tfrac12 L_2^k\Bigr).
\end{align*}
Since $[L_1^k,A]=[L_2^k,\widehat A]=0$, the commutators with
$\mathbf A=(L_1^N,L_2^M)$ give precisely the flows induced by
the Lax equations \eqref{laxeqL1}--\eqref{laxeqL2}.
\end{prf}

\begin{remark}\label{mth:alternative-choice}
The alternative choice
\[
 \overline R(X,\widehat X)
 =\Bigl(
 X_{\Delta,\geq1}-X_{\Delta,\leq0}
 +2\widehat X_{\Delta^*,\geq1},\,
 \widehat X_{\Delta^*,\geq1}-\widehat X_{\Delta^*,\leq0}
 +2X_{\Delta,\geq1}
 \Bigr)
\]
yields a different pair of compatible Poisson tensors on the same
MTH phase space. Appendix~\ref{app:alternative-mth} gives the
auxiliary decomposition of $\overline R$ and verifies the identities
required for this construction.
\end{remark}

\section{Hamiltonian structures for the bigraded modified Toda hierarchy}

In this section, we reduce the Poisson structures constructed for the
mToda hierarchy to the BMTH phase space.
The quadratic tensor can be restricted directly,
whereas the linear tensor requires a formal nonlocal
Dirac reduction. We then prove compatibility of the
reduced tensors and establish bi-Hamiltonian representations
for both families of BMTH flows.

\subsection{The bigraded modified Toda hierarchy}

For integers $a\leq b$, write
\[
 \mathcal D_{[a,b]}
 =\Bigl\{\sum_{j=a}^{b}u_j(s)\Lambda^j
         \;\Bigm|\; u_j\in\mathcal F\Bigr\}.
\]
The $(N,M)$-bigraded modified Toda hierarchy \cite{YangRuiCheng2024}
is obtained by imposing the constraints
\begin{equation}\label{bmth:constraints}
 A=\widehat A=\mathcal L,\qquad \mathcal L(1)=0.
\end{equation}
Since $A=L_1^N$ and $\widehat A=L_2^M$, the reduced phase space is
\begin{equation}\label{bmth:phase-space}
 \mathcal B_{N,M}
 =\Bigl\{\mathcal L=\sum_{j=-M}^{N}u_j(s)\Lambda^j
          \in\mathcal D_{[-M,N]}
          \;\Bigm|\; \sum_{j=-M}^{N}u_j(s)=0\Bigr\}.
\end{equation}
Its tangent space at $\mathcal L$ is
\[
 T_{\mathcal L}\mathcal B_{N,M}
 =\Bigl\{V=\sum_{j=-M}^{N}v_j(s)\Lambda^j
         \in\mathcal D_{[-M,N]}
         \;\Bigm|\; \sum_{j=-M}^{N}v_j(s)=0\Bigr\}.
\]

Define
\[
 \iota_{N,M}\colon\mathcal F\longrightarrow\mathcal D_{[-N,M]},
 \qquad
 h\longmapsto\sum_{j=-M}^{N}\Lambda^{-j}\cdot h.
\]
With respect to the bilinear form $\langle V,X\rangle=\langle VX\rangle$,
the annihilator of $T_{\mathcal L}\mathcal B_{N,M}$ in
$\mathcal D_{[-N,M]}$ is $\operatorname{im}\iota_{N,M}$. Hence
\begin{equation}\label{bmth:conormal-representative}
 T_{\mathcal L}^*\mathcal B_{N,M}
 \cong\mathcal D_{[-N,M]}\big/\operatorname{im}\iota_{N,M}.
\end{equation}
By \eqref{laxeqL1}--\eqref{laxeqL2}
and \eqref{dalta-adjoint}, the two families of BMTH flows are given by
\begin{align}
 \frac{\partial\mathcal L}{\partial x_k^{(1)}}
 &=[(L_1^k)_{\Lambda,>0}-\alpha(L_1^k),\mathcal L],\label{bmth:first-lax}\\
 \frac{\partial\mathcal L}{\partial x_k^{(2)}}
 &=[(L_2^k)_{\Lambda,<0}-\beta(L_2^k),\mathcal L],
 \qquad k\geq1.\label{bmth:second-lax}
\end{align}

\begin{lem}\label{bmth:right-factor}
For $\mathcal L\in\mathcal B_{N,M}$,
\begin{equation}\label{bmth:right-factor-formula}
 \mathcal L
 =\Big(\sum_{j=-M}^{N-1}v_j\Lambda^j\Big)\Delta,
 \qquad v_j=\sum_{i=j+1}^{N}u_i.
\end{equation}
Consequently, both $\mathcal L\Delta^{-1}$ and
$\mathcal L(\Delta^*)^{-1}$ are finite Laurent operators,
and
\begin{equation}\label{bmth:inverse-cancellation}
 \mathcal L+\mathcal L\Delta^{-1}
       +\mathcal L(\Delta^*)^{-1}=0.
\end{equation}
\end{lem}
\begin{prf}
The coefficient of $\Lambda^j$ in the product on the
right of \eqref{bmth:right-factor-formula} is
$v_{j-1}-v_j=u_j$, including the two endpoints,
where the lower endpoint uses $\sum_ju_j=0$.
Finally, $\Delta=-\Lambda\Delta^*$ gives
$\Delta(\Delta^*)^{-1}=-\Lambda$.
Substitution into the factorization proves
\eqref{bmth:inverse-cancellation}.
\end{prf}

\subsection{The quadratic Poisson structure}

We first reduce the quadratic MTH tensor. This
reduction is direct and will also be used to prove
compatibility after reducing the linear tensor.

\begin{thm}\label{bmth:quadratic-tensor}
For $\mathcal L\in\mathcal B_{N,M}$, set
$\mathbf A=(\mathcal L,\mathcal L)$. The quadratic Poisson tensor
$P_2$ induces a quadratic Poisson tensor
\[
 \mathcal Q_2(\mathcal L)\colon
 T_{\mathcal L}^*\mathcal B_{N,M}
 \longrightarrow T_{\mathcal L}\mathcal B_{N,M}.
\]
For every $(X,\widehat X)\in T_{\mathbf A}^*\mathcal U_{N,M}$,
\begin{equation}\label{bmth:quadratic-reduction}
 P_2(\mathbf A)(X,\widehat X)=(V,V),\qquad
 V=\mathcal Q_2(\mathcal L)
   \bigl[(X+\widehat X)_{\Lambda,[-N,M]}\bigr],
\end{equation}
where $[\,\cdot\,]$ denotes the class in
\eqref{bmth:conormal-representative}.
For $Z\in\mathcal D_{[-N,M]}$, the tensor is given by
\begin{align}
 \mathcal Q_2(\mathcal L)[Z]
 ={}&(\mathcal L Z)_{\Lambda,>0}\mathcal L
     -\mathcal L(Z\mathcal L)_{\Lambda,>0}
     -\frac12(c\mathcal L+\mathcal Lc)\notag\\
 &-\mathcal L\Delta^{-1}c
   +[\mathcal L,\alpha(Z\mathcal L)]
   -\frac12[\rho(c),\mathcal L],
 \qquad c=[Z,\mathcal L]_0.
 \label{bmth:quadratic-formula}
\end{align}
\end{thm}

\begin{prf}
Set $\mathbf A=(\mathcal L,\mathcal L)$ and write
\[
 P_2(\mathbf A)(X,\widehat X)=(V_1,V_2).
\]
Subtracting the two components in \eqref{mth:second-second} gives
\[
 V_1-V_2
 =-\bigl(\mathcal L+\mathcal L\Delta^{-1}
              +\mathcal L(\Delta^*)^{-1}\bigr)
       [X+\widehat X,\mathcal L]_0=0
\]
by \eqref{bmth:inverse-cancellation}. Denote their common value
by $V$. Since $(V_1,V_2)\in T_{\mathbf A}\mathcal U_{N,M}$,
the powers of $\Lambda$ in $V_1$ are at most $N$, and those in
$V_2$ are at least $-M$. Thus $V\in\mathcal D_{[-M,N]}$.

Let $Z=(X+\widehat X)_{\Lambda,[-N,M]}$. We claim that
\[
 P_2(\mathbf A)(X,\widehat X)=P_2(\mathbf A)(Z,0).
\]
Indeed, for any $\boldsymbol Y\in T_{\mathbf A}^*\mathcal U_{N,M}$,
the preceding argument gives
$P_2(\mathbf A)\boldsymbol Y=(W,W)$ with
$W\in\mathcal D_{[-M,N]}$. By skew-adjointness of $P_2$,
\begin{align*}
 \big\langle\boldsymbol Y,\,
   P_2(\mathbf A)\bigl((X,\widehat X)-(Z,0)\bigr)\big\rangle
 &=-\big\langle(W,W),(X-Z,\widehat X)\big\rangle\\
 &=-\langle W(X+\widehat X-Z)\rangle=0.
\end{align*}
The last equality holds because a term of degree $j$ in $W$
contributes to the zero coefficient only through a term of degree
$-j$, and $Z$ contains all such terms of $X+\widehat X$.
The claim follows by nondegeneracy of the bilinear form.

Substituting $(Z,0)$ into \eqref{mth:second-second} now gives
the right-hand side of \eqref{bmth:quadratic-formula} for $V$,
with $c=[Z,\mathcal L]_0$. To verify that $V(1)=0$, write
$\mathcal L=K\Delta$ as in Lemma~\ref{bmth:right-factor}, so that
$\mathcal L\Delta^{-1}=K$. Since $\mathcal L(1)=0$ and
$(Z\mathcal L)_{\Lambda,>0}(1)=\alpha(Z\mathcal L)$, we obtain
\begin{align*}
 V(1)
 &=-\mathcal L\bigl(\alpha(Z\mathcal L)\bigr)
   -\tfrac12\mathcal L(c)-K(c)
   +\mathcal L\bigl(\alpha(Z\mathcal L)\bigr)
   +\tfrac12\mathcal L\bigl(\rho(c)\bigr)\\
 &=\tfrac12 K\bigl(\Delta(\rho(c)-c)-2c\bigr)=0
\end{align*}
by \eqref{mth:rho-minus}. Together with the order bounds above,
this proves that $V\in T_{\mathcal L}\mathcal B_{N,M}$.

Finally, suppose that $Z'$ represents the same cotangent vector
as $Z$. By \eqref{bmth:conormal-representative},
$\langle W(Z'-Z)\rangle=0$ for every
$W\in T_{\mathcal L}\mathcal B_{N,M}$. We have just shown that
every value of $P_2(\mathbf A)$ has the form $(W,W)$ with $W$
in this tangent space. Hence, for every $\boldsymbol Y$ as above,
\[
 \big\langle\boldsymbol Y,P_2(\mathbf A)(Z'-Z,0)\big\rangle
 =-\big\langle P_2(\mathbf A)\boldsymbol Y,(Z'-Z,0)\big\rangle
 =0.
\]
By nondegeneracy of the bilinear form, it follows that
$P_2(\mathbf A)(Z'-Z,0)=0$. Thus $P_2(\mathbf A)(Z',0)=P_2(\mathbf A)(Z,0)$, and the common
component $V$ depends only on $[Z]$. Defining
$\mathcal Q_2(\mathcal L)[Z]=V$ gives
\eqref{bmth:quadratic-reduction} and \eqref{bmth:quadratic-formula}.
Hence $P_2$ restricts to the quadratic Poisson tensor
$\mathcal Q_2$ on $\mathcal B_{N,M}$.
\end{prf}

\begin{remark}
The quadratic Poisson structure obtained above agrees with the result
of \cite[Remark~17, (3.20)]{Oevel-quad}.
\end{remark}

\begin{remark}
The alternative quadratic tensor $\overline P_2$ does not, in general,
restrict directly to $\mathcal B_{N,M}$. Indeed,
$(\mathcal L,-\mathcal L)$ represents the zero cotangent vector on
$\mathcal B_{N,M}$, since
$\langle(V,V),(\mathcal L,-\mathcal L)\rangle=0$
for every $V\in T_{\mathcal L}\mathcal B_{N,M}$. A direct restriction
would therefore require
$\overline P_2((\mathcal L,\mathcal L))(\mathcal L,-\mathcal L)=0$.
However,
\[
 \overline P_2((\mathcal L,\mathcal L))(\mathcal L,-\mathcal L)
 =(W,W),\qquad
 W=2\bigl[(\mathcal L^2)_{\Delta,\geq1},\mathcal L\bigr],
\]
which is generally nonzero.
\end{remark}

\subsection{Dirac reduction of the linear tensor}

\begin{thm}\label{bmth:first-tensor}
The Dirac reduction of the linear Poisson tensor $P_1$ yields
a Poisson tensor
\[
 \mathcal Q_1(\mathcal L)\colon
 T_{\mathcal L}^*\mathcal B_{N,M}
 \longrightarrow T_{\mathcal L}\mathcal B_{N,M}
\]
given, for $X\in\mathcal D_{[-N,M]}$, by
\begin{equation}\label{bmth:first-formula}
 \mathcal Q_1(\mathcal L)[X]
 =\bigl[\widetilde X_{\Lambda,>0}-\alpha(\widetilde X)-f,
        \mathcal L\bigr]
  -[\widetilde X,\mathcal L]_{\Lambda,\geq0},
\end{equation}
where $[X]$ denotes the class of $X$ in
\eqref{bmth:conormal-representative} and
\begin{equation}\label{bmth:first-correction}
 \begin{aligned}
 h&=(\mathcal L^*)^{-1}\bigl([X,\mathcal L]_0\bigr),\\
 \widetilde X&=X-\iota_{N,M}(h),\\
 f&=\mathcal L^{-1}\bigl(\alpha([\widetilde X,\mathcal L])\bigr).
 \end{aligned}
\end{equation}
The corresponding Poisson bracket
\[
 \{F,G\}_1^{\mathrm{BM}}(\mathcal L)
 =\left\langle
    \frac{\delta F}{\delta\mathcal L},
    \mathcal Q_1(\mathcal L)
    \frac{\delta G}{\delta\mathcal L}
   \right\rangle
\]
is compatible with $\{\cdot,\cdot\}_2^{\mathrm{BM}}$.
\end{thm}

\begin{prf}
Write $\mathbf A=(A,\widehat A)\in \mathcal U_{N,M}$, where $A=\sum_j a_j\Lambda^j$
and $\widehat A=\sum_j\widehat a_j\Lambda^j$. To apply the block
Dirac reduction formula of Carlet \cite[Lemma~4]{Hamil-2toda}, set
\[
 \Theta(A,\widehat A)
 =\left(\sum_{j=-M}^{N}a_j,\,a_0-\widehat a_0\right),
 \qquad U=\ker\Theta.
\]
Let $V$ be the space of pairs of zero-order operators, written as
\[
 V=\{(p,p-q)\mid p,q\in\mathcal F\}.
\]
This parametrization gives $\Theta(p,p-q)=(p,q)$. Hence, for
$(p,q)=\Theta(A,\widehat A)$, the decomposition
$\mathcal U_{N,M}=U\oplus V$ is given by
\[
 (A,\widehat A)
 =\underbrace{(A-p,\,\widehat A-p+q)}_{\in U}
  +\underbrace{(p,p-q)}_{\in V}.
\]

At $\mathbf A\in U$, we have
\[
 T_{\mathbf A}\mathcal U_{N,M}
 =T_{\mathbf A}U\oplus T_{\mathbf 0}V,
\]
where $T_{\mathbf 0}V=V$ and
\[
 T_{\mathbf A}U
 =\Bigl\{(W,\widehat W)\in T_{\mathbf A}\mathcal U_{N,M}
       \,\Big|\,
       \sum_{j=-M}^{N}w_j=0,\quad w_0=\widehat w_0\Bigr\}.
\]
With respect to this decomposition and its dual, write
\[
 P_1(\mathbf A)=
 \begin{pmatrix}
  P_{UU} & P_{UV}\\
  P_{VU} & P_{VV}
 \end{pmatrix}
 \colon T_{\mathbf A}^*U\oplus T_{\mathbf 0}^*V
 \longrightarrow T_{\mathbf A}U\oplus T_{\mathbf 0}V.
\]

To compute $P_{VV}$, let $(h,f)$ denote the covector on $V$
whose value at $(p,p-q)$ is $\langle hp+fq\rangle$.
For a tangent vector $(W,\widehat W)$, the parameters of its
$V$-component are
\[
 p=\sum_{j=-M}^{N}w_j,\qquad q=w_0-\widehat w_0.
\]
Substitution gives
\[
 \langle hp+fq\rangle
 =\big\langle W\bigl(\iota_{N,M}(h)+f\bigr)\big\rangle
  -\langle\widehat Wf\rangle.
\]
Thus the extension of $(h,f)$ that vanishes on $T_{\mathbf A}U$ is
\[
 \Theta^*(h,f)=\bigl(\iota_{N,M}(h)+f,-f\bigr).
\]
Applying $P_1(\mathbf A)$ to this extension and reading off the
two parameters of its $V$-component gives the matrix of $P_{VV}$
in the coordinates $(p,q)$,
\[
P_{VV}=\Theta P_1(\mathbf A)\Theta^*.
\]
Since $\Theta^*(0,f)=(f,-f)$, formula \eqref{mth:linear-formula}
gives
\[
 P_1(\mathbf A)(f,-f)=(W,W),\qquad
 W=-[f,A]_{\Lambda,>0}-[f,\widehat A]_{\Lambda,<0}.
\]
The second component of $\Theta(W,W)$ is zero. Summing the
coefficients of $W$ from degree $-M$ to degree $N$ gives
\[
P_{VV}(0,f)=(K_{\mathbf A}(f),0),\qquad
 K_{\mathbf A}
 =\sum_{j=1}^{N}a_j(\Lambda^j-1)
  +\sum_{j=-M}^{-1}\widehat a_j(\Lambda^j-1).
\]
By skew-adjointness, $P_{VV}$ has the form
\[
P_{VV}=
 \begin{pmatrix}
  C_{11} & K_{\mathbf A}\\
  -K_{\mathbf A}^* & 0
 \end{pmatrix}.
\]
Sine $K_{\mathbf A}$ is formally invertible,
the second row of $P_{VV}(h,f)=(p,q)$ determines $h$,
and the first row then determines $f$. Hence $P_{VV}$ is
invertible.

At $\mathbf A\in U$, the original Poisson tensor is
\[
 P_1(\mathbf A)\colon
 T_{\mathbf A}^*\mathcal U_{N,M}
 \longrightarrow T_{\mathbf A}\mathcal U_{N,M}.
\]
By Carlet's block formula, its reduction to $U$ is
\[
 P_{UU}-P_{UV}P_{VV}^{-1}P_{VU}\colon
 T_{\mathbf A}^*U\longrightarrow T_{\mathbf A}U.
\]

To evaluate the reduced tensor on $\xi\in T_{\mathbf A}^*U$,
choose $\boldsymbol X\in T_{\mathbf A}^*\mathcal U_{N,M}$ whose
restriction to $T_{\mathbf A}U$ is $\xi$. Since
$T_{\mathbf A}U=\ker\Theta$, the corrected covector
$\boldsymbol X-\Theta^*\lambda$ also restricts to $\xi$.
Its image under $P_1(\mathbf A)$ belongs to $T_{\mathbf A}U$
precisely when
\[
 \Theta P_1(\mathbf A)(\boldsymbol X-\Theta^*\lambda)=0,
 \qquad\text{equivalently}\qquad
 P_{VV}\lambda=\Theta P_1(\mathbf A)\boldsymbol X.
\]
Thus the value of the reduced tensor on $\xi$ is
$P_1^D(\mathbf A)\boldsymbol X$, where
\[
 \begin{aligned}
 P_1^D(\mathbf A)\colon&
 T_{\mathbf A}^*\mathcal U_{N,M}\longrightarrow T_{\mathbf A}U,\\
 P_1^D(\mathbf A)\boldsymbol X
 &=
 P_1(\mathbf A)\bigl(
 \boldsymbol X-\Theta^*P_{VV}^{-1}\Theta P_1(\mathbf A)\boldsymbol X
 \bigr).
 \end{aligned}
\]
In block coordinates, if $\boldsymbol X=(\xi,\eta)$, then
\[
 P_1^D(\mathbf A)\boldsymbol X
 =\bigl(P_{UU}-P_{UV}P_{VV}^{-1}P_{VU}\bigr)\xi.
\]
Hence this value depends only on $\xi$.

We now fix $\mathbf A=(\mathcal L,\mathcal L)$ and show that
$P_1^D$ restricts to $\mathcal B_{N,M}$. For an arbitrary
$\boldsymbol X$, let $(Y,\widehat Y)$ be its corrected covector
and write
\[
 (W,\widehat W)=P_1^D(\mathbf A)\boldsymbol X
               =P_1(\mathbf A)(Y,\widehat Y).
\]
Set $c=[Y,\mathcal L]_0+[\widehat Y,\mathcal L]_0$.
Subtracting the two components of \eqref{mth:linear-formula} gives
\[
 W-\widehat W=-c-\Delta^{-1}\cdot c-(\Delta^*)^{-1}\cdot c.
\]
The last two terms have zero constant coefficient. Since
$(W,\widehat W)\in T_{\mathbf A}U$, we have $w_0=\widehat w_0$.
Taking the zero coefficient therefore gives $c=0$, and hence
$W=\widehat W$. The order bounds on the two components imply
$W\in\mathcal D_{[-M,N]}$, while the first component of
$\Theta(W,W)=0$ gives $W(1)=0$. 
Thus every value of
$P_1^D(\mathbf A)$ has the form $(W,W)$ with
$W\in T_{\mathcal L}\mathcal B_{N,M}$.Its restriction therefore defines a
Poisson tensor $\mathcal Q_1(\mathcal L)$ on the cotangent
classes of $\mathcal B_{N,M}$.

To compute $\mathcal Q_1(\mathcal L)[X]$, use the lift $(X,0)$
and put $\lambda=(h,-f)$. Then
\[
 (X,0)-\Theta^*(h,-f)=(\widetilde X+f,-f),
 \qquad \widetilde X=X-\iota_{N,M}(h).
\]
For this corrected covector, $c=0$ reads
$[\widetilde X,\mathcal L]_0=0$. Writing
$\mathcal L=\sum_{j=-M}^{N}u_j\Lambda^j$ and using
$\sum_j u_j=0$, we find
\[
 [\iota_{N,M}(h),\mathcal L]_0
 =\sum_{j=-M}^{N}\Lambda^{-j}(u_jh)
  -\left(\sum_{j=-M}^{N}u_j\right)h
 =\mathcal L^*(h).
\]
Hence $h=(\mathcal L^*)^{-1}([X,\mathcal L]_0)$.
Substituting $(\widetilde X+f,-f)$ into
\eqref{mth:linear-formula} gives the common component
\[
 W=[\widetilde X_{\Lambda,>0}-\alpha(\widetilde X)-f,\mathcal L]
   -[\widetilde X,\mathcal L]_{\Lambda,\geq0}.
\]
Since $\mathcal L(1)=0$,
$\widetilde X_{\Lambda,>0}(1)=\alpha(\widetilde X)$ and
$[\widetilde X,\mathcal L]_0=0$, evaluation at $1$ gives
\[
 0=W(1)=\mathcal L(f)-\alpha([\widetilde X,\mathcal L]).
\]
This determines $f$ as in \eqref{bmth:first-correction}.
Since $\mathcal Q_1(\mathcal L)[X]=W$,
\eqref{bmth:first-formula} follows.

Finally, apply the same block reduction to the Poisson pencil
$P_t=P_1+tP_2$, formally in $t$. The $VV$-block is
\[
 \Theta P_t\Theta^*=P_{VV}+t\,\Theta P_2\Theta^*.
\]
Since $P_{VV}$ is invertible, this block is invertible as a
formal power series in $t$. At $\mathbf A=(\mathcal L,\mathcal L)$,
Theorem~\ref{bmth:quadratic-tensor} gives
$\Theta P_2(\mathbf A)=0$, and skew-adjointness gives
$P_2(\mathbf A)\Theta^*=0$. Thus 
\[
 P_t^D(\mathbf A)=P_1^D(\mathbf A)+tP_2(\mathbf A).
\]
Its restriction to $\mathcal B_{N,M}$ is the Poisson pencil
$\mathcal Q_1+t\mathcal Q_2$, proving compatibility.
\end{prf}

\subsection{The reduced Hamiltonian representations}

For $k\geq1$, define
\begin{equation}\label{bmth:Hamiltonians}
 \mathcal H_k^{(1)}=\frac{N}{k}\langle L_1^k\rangle,
 \qquad
 \mathcal H_k^{(2)}=-\frac{M}{k}\langle L_2^k\rangle.
\end{equation}

\begin{thm}\label{bmth:bihamiltonian}
The two families of flows of the $(N,M)$-bigraded modified Toda
hierarchy admit the bi-Hamiltonian representations
\begin{align}
 \frac{\partial\mathcal L}{\partial x_k^{(1)}}
 &=\mathcal Q_2(\mathcal L)
       \frac{\delta\mathcal H_k^{(1)}}{\delta\mathcal L}
  =\mathcal Q_1(\mathcal L)
       \frac{\delta\mathcal H_{k+N}^{(1)}}{\delta\mathcal L},
 \label{bmth:first-Hamiltonian-flow}\\
 \frac{\partial\mathcal L}{\partial x_k^{(2)}}
 &=\mathcal Q_2(\mathcal L)
       \frac{\delta\mathcal H_k^{(2)}}{\delta\mathcal L}
  =\mathcal Q_1(\mathcal L)
       \frac{\delta\mathcal H_{k+M}^{(2)}}{\delta\mathcal L},
 \qquad k\geq1.
 \label{bmth:second-Hamiltonian-flow}
\end{align}
\end{thm}
\begin{prf}
As in the proof of Theorem~\ref{mth:bihamiltonian}, the variations
of $\mathcal H_k^{(1)}$ and $\mathcal H_k^{(2)}$ are given by
$L_1^{k-N}$ and $-L_2^{k-M}$, respectively. Their projections onto
$\mathcal D_{[-N,M]}$ represent the reduced variational derivatives.
By Theorem~\ref{bmth:quadratic-tensor}, the corresponding
$\mathcal Q_2$-flows are \eqref{bmth:first-lax}
and \eqref{bmth:second-lax}.

It remains to compute the Dirac corrections for $\mathcal Q_1$.
For the first family, use $X=(L_1^k)_{\Lambda,\geq-N}$, whose
projection onto $\mathcal D_{[-N,M]}$ represents
$\delta\mathcal H_{k+N}^{(1)}/\delta\mathcal L$.
Since $[L_1^k,\mathcal L]=0$, the commutator $[X,\mathcal L]$
is strictly negative. Thus $h=f=0$ in
\eqref{bmth:first-correction}, and \eqref{bmth:first-formula}
gives \eqref{bmth:first-lax}.

For the second family, put $Y=(L_2^k)_{\Lambda,\leq M}$ and use
$X=-Y$. The commutator $[-Y,\mathcal L]$ is strictly positive,
so $h=0$. Since $\mathcal L(1)=0$, we have
\[
 \alpha([-Y,\mathcal L])
 =[-Y,\mathcal L](1)=\mathcal L\bigl(Y(1)\bigr),
 \qquad f=Y(1).
\]
Hence \eqref{bmth:first-formula} yields
\begin{align*}
 \mathcal Q_1(\mathcal L)
 \frac{\delta\mathcal H_{k+M}^{(2)}}{\delta\mathcal L}
 =[Y_{\Lambda,\leq0}+\alpha(Y)-Y(1),\mathcal L]=[(L_2^k)_{\Lambda,<0}-\beta(L_2^k),\mathcal L],
\end{align*}
where we used $Y(1)=Y_0+\alpha(Y)+\beta(Y)$.
This gives \eqref{bmth:second-lax} and completes the proof.
\end{prf}

\section{Hamiltonian representations of the logarithmic flows}
\label{ebmth:logarithmic-Hamiltonians}
In this section, we construct Hamiltonians for the logarithmic flows
of the extended bigraded modified Toda hierarchy using the logarithmic variation formula.
We then show that the compatible Poisson tensors
obtained for the BMTH also yield bi-Hamiltonian
representations and recursion relations for these flows.

Let us first recall the definition of the extended bigraded modified Toda hierarchy
\cite{YangRuiCheng2024}.
Let $W_1$ and $W_2$ be the dressing operators of the mToda hierarchy
\[
 W_1=\sum_{j\geq0}w_{1,j}\Lambda^{-j},
 \qquad
 W_2=\sum_{j\geq0}w_{2,j}\Lambda^j,
\]
with invertible leading coefficients, satisfying
\[
 \mathcal L
 =W_1\Lambda^NW_1^{-1}
 =W_2\Lambda^{-M}W_2^{-1}.
\]
Thus $W_1$ and $W_2$ correspond to the two chosen
one-sided roots of $\mathcal L$.
Define
\[
 \log_+\mathcal L=W_1N\partial_sW_1^{-1},
 \qquad
 \log_-\mathcal L=-W_2M\partial_sW_2^{-1},
\]
and
\[
 \log\mathcal L
 =\frac1{2N}\log_+\mathcal L
  +\frac1{2M}\log_-\mathcal L,
 \qquad
 \nu=\frac1{2N}+\frac1{2M}.
\]
With this normalization, the logarithmic variation
formula \cite{Carlet2006}
reads
\begin{equation}\label{ebmth:logarithmic-variation-identity}
 \left\langle
   \mathcal L^m\delta(\log\mathcal L)
 \right\rangle
 =\nu\left\langle
   \mathcal L^{m-1}\delta\mathcal L
 \right\rangle,
 \qquad m\geq1.
\end{equation}

Introduce the difference operators
\[
 U=\frac1N\log_+\mathcal L-\partial_s,
 \qquad
 V=\frac1M\log_-\mathcal L+\partial_s.
\]
Then $U=U_{\Lambda,\leq0}$,
$V=V_{\Lambda,\geq0}$, $U+V=2\log\mathcal L$, and
\begin{equation}\label{ebmth:logarithmic-commutators}
 [U,\mathcal L]=-\partial_s\mathcal L,
 \qquad
 [V,\mathcal L]=\partial_s\mathcal L,
\end{equation}
where $\partial_s\mathcal L$ denotes the
coefficientwise derivative.

The logarithmic flows of  the BMTH \cite{YangRuiCheng2024} are defined by
\begin{equation*}
 \frac{\partial\mathcal L}{\partial y_m}
 =[(2\mathcal L^m\log\mathcal L)_{\Delta,\geq1},
      \mathcal L],
 \qquad m\geq1.
\end{equation*}
For
\[
 B_m=(\mathcal L^mU)_{\Delta,\geq1}
      -(\mathcal L^mV)_{\Delta^*,\geq1},
\]
these equations have the equivalent form
\begin{equation}\label{ebmth:finite-logarithmic-generator}
 \frac{\partial\mathcal L}{\partial y_m}
 =\mathcal L^m\partial_s\mathcal L+[B_m,\mathcal L];
\end{equation}
see \cite[Section~3.1]{YangRuiCheng2024}.

\begin{thm}\label{ebmth:logarithmic-bihamiltonian}
For $m\geq1$, define
\begin{equation}\label{ebmth:logarithmic-Hamiltonian}
 \mathcal H_m^{\log}
 =\frac2m\left\langle
   \mathcal L^m\left(\log\mathcal L-\frac{\nu}{m}\right)
  \right\rangle.
\end{equation}
Then the logarithmic flows
\eqref{ebmth:finite-logarithmic-generator} admit the compatible
Hamiltonian representations
\begin{equation}\label{ebmth:logarithmic-bihamiltonian-formula}
 \frac{\partial\mathcal L}{\partial y_m}
 =\mathcal Q_2(\mathcal L)
       \frac{\delta\mathcal H_m^{\log}}{\delta\mathcal L}
 =\mathcal Q_1(\mathcal L)
       \frac{\delta\mathcal H_{m+1}^{\log}}{\delta\mathcal L}.
\end{equation}
The variational derivative admits the finite
representative
\[
 \frac{\delta\mathcal H_m^{\log}}{\delta\mathcal L}
 =\bigl(2\mathcal L^{m-1}\log\mathcal L
   \bigr)_{\Lambda,[-N,M]}.
\]
\end{thm}

\begin{prf}
By \eqref{ebmth:logarithmic-variation-identity},
\[
 \delta\mathcal H_m^{\log}
 =\big\langle 2\mathcal L^{m-1}\log\mathcal L\,
                \delta\mathcal L\big\rangle.
\]
Since $\delta\mathcal L$ has powers in $[-M,N]$, this gives
the stated finite representative of the variational derivative.

Set $\mathbf A=(\mathcal L,\mathcal L)$. For the linear
representation, \eqref{ebmth:logarithmic-commutators} gives
\[
 [\mathcal L^mU,\mathcal L]=-\mathcal L^m\partial_s\mathcal L,
 \qquad
 [\mathcal L^mV,\mathcal L]=\mathcal L^m\partial_s\mathcal L.
\]
Substituting into \eqref{mth:linear-formula} and using the
definition of $B_m$, we obtain
\begin{equation}\label{ebmth:linear-logarithmic-image}
 P_1(\mathbf A)(\mathcal L^mU,\mathcal L^mV)=(W_m,W_m),
 \qquad
 W_m=\mathcal L^m\partial_s\mathcal L+[B_m,\mathcal L].
\end{equation}
The order bounds on the two components of $P_1$ give
$W_m\in\mathcal D_{[-M,N]}$. Since
$\mathcal L(1)=B_m(1)=(\partial_s\mathcal L)(1)=0$,
we also have $W_m(1)=0$. Thus $\Theta(W_m,W_m)=0$,
and the Dirac formula gives
\[
 P_1^D(\mathbf A)(\mathcal L^mU,\mathcal L^mV)
 =P_1(\mathbf A)(\mathcal L^mU,\mathcal L^mV)
 =(W_m,W_m).
\]
Moreover, for every $\delta\mathcal L\in
T_{\mathcal L}\mathcal B_{N,M}$,
\[
 \big\langle(\mathcal L^mU,\mathcal L^mV),
             (\delta\mathcal L,\delta\mathcal L)\big\rangle
 =\big\langle 2\mathcal L^m\log\mathcal L\,\delta\mathcal L\big\rangle
 =\delta\mathcal H_{m+1}^{\log}.
\]
Hence $(\mathcal L^mU,\mathcal L^mV)$ and any finite representative of $\delta\mathcal H_{m+1}^{\log}/\delta\mathcal L$ placed in the first component give the same result under $P_1^D(\mathbf A)$.  Therefore, by Theorem~\ref{bmth:first-tensor},
\[
 \mathcal Q_1(\mathcal L)
 \frac{\delta\mathcal H_{m+1}^{\log}}{\delta\mathcal L}=W_m.
\]

For the quadratic representation, set
\[
 X=\mathcal L^{m-1}U,\qquad
 \widehat X=\mathcal L^{m-1}V,\qquad
 C_m=\mathcal L^{m-1}\partial_s\mathcal L.
\]
By \eqref{ebmth:logarithmic-commutators},
$[X,\mathcal L]=-C_m$ and $[\widehat X,\mathcal L]=C_m$.
Hence $c=0$ in \eqref{mth:second-second}, and
\[
 X\mathcal L=\mathcal L^mU-C_m,\qquad
 \widehat X\mathcal L=\mathcal L^mV+C_m.
\]
Since $C_m(1)=0$, we have
$\alpha(C_m)+\beta(C_m)=-(C_m)_0$. Substituting into the
first component of \eqref{mth:second-second} and collecting the
zero-coefficient terms gives
\begin{align*}
 \bigl(P_2(\mathbf A)(X,\widehat X)\bigr)_1
 &=[B_m,\mathcal L]+\mathcal L\bigl(C_m-(C_m)_0\bigr)
   +[\mathcal L,(C_m)_0]+(C_m)_0\mathcal L\\
 &=[B_m,\mathcal L]+\mathcal LC_m=W_m.
\end{align*}
As $X+\widehat X=2\mathcal L^{m-1}\log\mathcal L$,
\eqref{bmth:quadratic-reduction} yields
\[
 \mathcal Q_2(\mathcal L)
 \frac{\delta\mathcal H_m^{\log}}{\delta\mathcal L}
 =W_m=\frac{\partial\mathcal L}{\partial y_m},
\]
where the last equality follows from
\eqref{ebmth:finite-logarithmic-generator}.
Together with the linear representation, this proves
\eqref{ebmth:logarithmic-bihamiltonian-formula}.
\end{prf}
\begin{example}[The $(1,1)$ case]
Let
\[
 \mathcal L=a\Lambda-c+b\Lambda^{-1}=K\Delta,\qquad
 c=a+b,\qquad K=a-b\Lambda^{-1},\qquad K^*=a-\Lambda\cdot b.
\]
For a functional $F(a,b)$, write
\[
 \nabla F=\binom pq,\qquad
 p=\frac{\delta F}{\delta a},\qquad q=\frac{\delta F}{\delta b}.
\]
Since $\delta F=\langle\delta\mathcal L\,X\rangle$ for
$X=\Lambda^{-1}\cdot p+\Lambda\cdot q$, write
\[
 \mathcal Q_i(\mathcal L)[X]
 =a_i\Lambda-(a_i+b_i)+b_i\Lambda^{-1},
 \qquad Q_i\nabla F=\binom{a_i}{b_i},\qquad i=1,2.
\]

For $\mathcal Q_1$, we have
$[X,\mathcal L]_0=\Delta^*(ap-\Lambda(bq))$ and
$\mathcal L^*=\Delta^*K^*$. Setting
\[
 h=(K^*)^{-1}\bigl(ap-\Lambda(bq)\bigr),\qquad
 g=K^{-1}(ap-bq),
\]
we obtain from \eqref{bmth:first-formula}
\[
 a_1=a(h-g),\qquad b_1=b\bigl(\Lambda^{-1}(g)-h\bigr).
\]
Similarly, \eqref{bmth:quadratic-formula} gives
\[
 a_2=a\Delta(bq),\qquad b_2=-b\Delta^*(ap).
\]
Thus the reduced Poisson tensors in the variables $a,b$ are
\[
 Q_1=
 \begin{pmatrix}
  a\bigl((K^*)^{-1}-K^{-1}\bigr)a
  &
  a\bigl(K^{-1}-(K^*)^{-1}\Lambda\bigr)b
  \\[2mm]
  b\bigl(\Lambda^{-1}K^{-1}-(K^*)^{-1}\bigr)a
  &
  b\bigl((K^*)^{-1}\Lambda-\Lambda^{-1}K^{-1}\bigr)b
 \end{pmatrix},
 \qquad
 Q_2=
 \begin{pmatrix}
  0 & a\Delta b\\
  -b\Delta^*a & 0
 \end{pmatrix}.
\]

The ordinary Hamiltonians
\[
 \mathcal H_1^{(1)}=-\langle c\rangle,\qquad
 \mathcal H_2^{(1)}=\frac12\langle c^2+2ab^{(1)}\rangle
\]
have gradients
\[
 \nabla\mathcal H_1^{(1)}=\binom{-1}{-1},\qquad
 \nabla\mathcal H_2^{(1)}=\binom{c+b^{(1)}}{c+a^{(-1)}}.
\]
Hence the first ordinary flow is
\[
 \frac{\partial}{\partial x_1^{(1)}}\binom ab
 =Q_2\nabla\mathcal H_1^{(1)}
 =Q_1\nabla\mathcal H_2^{(1)}
 =\binom{a(b-b^{(1)})}{b(a^{(-1)}-a)}.
\]

For the first logarithmic flow, put
\[
 w=\Delta^{-1}(\partial_s\log a)
   -(\Delta^*)^{-1}(\partial_s\log b).
\]
Since $\nu=1$, the Hamiltonians
\eqref{ebmth:logarithmic-Hamiltonian} become
\begin{align*}
 \mathcal H_1^{\log}
 &=-\langle cw\rangle,\\
 \mathcal H_2^{\log}
 &=\frac12\left\langle
   \bigl(c^2+ab^{(1)}+ba^{(-1)}\bigr)w
   +c\Bigl(\Delta^{-1}(\partial_s c)
         -(\Delta^*)^{-1}(\partial_s c)\Bigr)
   \right\rangle.
\end{align*}
Using $(\Delta^{-1}\partial_s)^*=-(\Delta^*)^{-1}\partial_s$,
we obtain
\[
 \nabla\mathcal H_1^{\log}
 =
 \begin{pmatrix}
  -w+\dfrac1a(\Delta^*)^{-1}(\partial_s c)\\[3pt]
  -w-\dfrac1b\Delta^{-1}(\partial_s c)
 \end{pmatrix}.
\]
Thus \eqref{ebmth:logarithmic-bihamiltonian-formula} takes the form
\[
 \frac{\partial}{\partial y_1}\binom ab
 =Q_2\nabla\mathcal H_1^{\log}
 =Q_1\nabla\mathcal H_2^{\log}
 =
 \begin{pmatrix}
  -a\bigl(\partial_s c+\Delta(bw)\bigr)\\[2pt]
  -b\bigl(\partial_s c-\Delta^*(aw)\bigr)
 \end{pmatrix}.
\]
\end{example}

% ======================================================================
\section{Conclusion}\label{sec:conclusion}

In this paper, we have constructed compatible linear and quadratic
Poisson tensors(see Theorem~\ref{mth:linear-tensor} and \ref{mth:second-tensor}) for the mToda hierarchy and established
bi-Hamiltonian representations for its two families
of flows (Theorem~\ref{mth:bihamiltonian}).
For the BMTH, we have obtained an explicit compatible
Poisson pair(see Theorem~\ref{bmth:quadratic-tensor} and \ref{bmth:first-tensor}), together with the corresponding Hamiltonian
representations and recursion relations
(Theorem~\ref{bmth:bihamiltonian}).
Furthermore, we have constructed the logarithmic
Hamiltonians of the EBMTH and proved that the same
BMTH Poisson pair also governs its logarithmic flows
(Theorem~\ref{ebmth:logarithmic-bihamiltonian}).
These results provide a common Hamiltonian framework
for the modified Toda hierarchy, its bigraded reductions
and their logarithmic extensions.

This construction is not a straightforward adaptation
of classical methods\cite{STS-rmatix,Oevel-poibracket,Li-nolinear,Hamil2bkp-2toda,Oevel-quad,Suris-quad,Hamil-2toda}. The two obstacles encountered,
together with the methods used to address them,
may also offer insights into the study of other
integrable systems.
The first is the modified character of the projections.
The coupled $R$-matrix on
$\mathcal F(\Delta)\times\mathcal F(\Delta^*)$
has a skew-symmetric part that does not satisfy
the modified Yang--Baxter equation, so the standard
quadratic construction used for the Toda hierarchy
does not apply directly~\cite{Hamil-2toda}.
We therefore extend Oevel's auxiliary-operator
construction~\cite{Oevel-quad} to the coupled algebra
within Suris's generalized framework~\cite{Suris-quad},
obtaining a quadratic Poisson structure compatible
with the linear one.
The second difficulty concerns the reduction of the
Poisson tensors constructed for the mToda hierarchy
under the constraints $A=\widehat A=\mathcal L$ and
$\mathcal L(1)=0$. To define a Poisson tensor on the BMTH phase space,
the reduced tensor must map cotangent vectors into
the tangent space of this constrained manifold,
and its action must be independent of the choice
of cotangent representative.
The quadratic mToda tensor satisfies these requirements
directly, whereas the linear one requires a formal
nonlocal Dirac reduction.
The choice of $R$-matrix is essential here:
Appendix~A gives another bi-Hamiltonian structure
for the mToda hierarchy whose quadratic tensor
does not descend to the BMTH.
This shows that the bigraded constraints impose
additional requirements on the construction
of the $R$-matrix.

A natural continuation of this work is to study the
dispersionless limit of the mToda Poisson structures
and investigate whether they admit an infinite-dimensional
Frobenius-manifold interpretation, motivated by the
corresponding developments for the Toda
hierarchy~\cite{CarletDubrovinMertens2011,WuZuo2014}.
On this basis, one may examine the geometric meaning
of the bigraded constraints and determine whether
they lead to a finite-dimensional Frobenius structure
for the BMTH. A key issue is the behavior of the nonlocal Dirac
terms in the dispersionless limit, including whether
taking this limit is compatible with the reduction
performed here. These questions require further analysis of the
limiting Poisson structures and their restriction
to the bigraded phase space.

\noindent{\bf Acknowledgments}:

The authors thank Jipeng Cheng and Chaozhong Wu for helpful discussions. \\

\noindent{\bf Conflict of Interest}:

 The authors have no conflicts to disclose.\\

\noindent{\bf Data availability}:

Date sharing is not applicable to this article as no new data were created or analyzed in this study.

\appendix
\section{An alternative Hamiltonian construction for the mToda hierarchy }
\label{app:alternative-mth}

This appendix gives an alternative $R$-matrix and its auxiliary
decomposition. Bars distinguish this construction from the
one used in the main text.
The phase space $\mathcal U_{N,M}$ and the Lax equations of mToda hierarchy
remain the same.

Choosing $(a,b,c,d,e,f)=(1,-1,2,1,-1,2)$ in
Proposition~\ref{prp:Rabcd} gives the $R$-matrix
\begin{align}
\overline R(X,\hat{X})=(X_{\Delta,\geq1}-X_{\Delta,\leq0}+2\hat{X}_{\Delta^*,\geq1},\hat{X}_{\Delta^*,\geq1}-\hat{X}_{\Delta^*,\leq0}+2X_{\Delta,\geq1}),\label{alt:Rmatrix}
\end{align}
Equivalently,
\begin{align*}
 \overline R(X,\widehat X)=\bigl(
 &D(X)-X_0+2\widehat X_{\Lambda,<0}
     -2\alpha(X)-2\beta(\widehat X),\\
 &-D(\widehat X)-\widehat X_0+2X_{\Lambda,>0}
     -2\alpha(X)-2\beta(\widehat X)
 \bigr).
\end{align*}
By Lemma~\ref{mth:basic-adjoints}, the adjoint of the $\overline R$-matrix \eqref{alt:Rmatrix} is
\begin{align*}
 \overline R^*(X,\widehat X)=\bigl(
 &-D(X)-X_0+2\widehat X_{\Lambda,<0}
       -2\Delta^{-1}s_{\boldsymbol X},\\
 &D(\widehat X)-\widehat X_0+2X_{\Lambda,>0}
       -2(\Delta^*)^{-1}s_{\boldsymbol X}\bigr).
\end{align*}
\begin{thm}
For $\mathbf A=(A,\widehat A)\in\mathcal U_{N,M}$, the linear Poisson
tensor associated with $\overline R$ is given by
\[
 \overline P_1(\mathbf A)(X,\widehat X)
 =\bigl(\overline P_1^{(1)}(\mathbf A)(X,\widehat X),\,
        \overline P_1^{(2)}(\mathbf A)(X,\widehat X)\bigr),
 \qquad (X,\widehat X)\in T_{\mathbf A}^*\mathcal U_{N,M},
\]
where
\begin{align*}
 \bigl(\overline P_1(\mathbf A)\boldsymbol X\bigr)_1
 ={}&[X,A]_{\Lambda,<0}
     +[\widehat X,\widehat A]_{\Lambda,<0}
     -[X_{\Lambda,\leq0}-\widehat X_{\Lambda,<0},A]\\
 &+[A,\alpha(X)+\beta(\widehat X)]-\Delta^{-1}\cdot c,\\
 \bigl(\overline P_1(\mathbf A)\boldsymbol X\bigr)_2
 ={}&[X,A]_{\Lambda,>0}
     +[\widehat X,\widehat A]_{\Lambda,>0}
     +[X_{\Lambda,>0}-\widehat X_{\Lambda,\geq0},\widehat A]\\
 &+[\widehat A,\alpha(X)+\beta(\widehat X)]
     -(\Delta^*)^{-1}\cdot c,
\end{align*}
where $c=[X,A]_0+[\widehat X,\widehat A]_0$.
\end{thm}

\subsection{The quadratic Poisson structure}

 For $\boldsymbol X\in\fg$, define
\begin{align}
 \overline A_1\boldsymbol X=\bigl(
 &D(X)+\rho(s_{\boldsymbol X})-\widehat X_0
       -2\beta(\widehat X),\notag\\
 &-D(\widehat X)+\rho(s_{\boldsymbol X})+X_0
       -2\beta(\widehat X)
       +2(\Delta^*)^{-1}s_{\boldsymbol X}
 \bigr),\label{alt:mth:A1}\\
 \overline A_2\boldsymbol X=\bigl(
 &D(X)-\rho(s_{\boldsymbol X})+\widehat X_0
       -2\alpha(X)+2\Delta^{-1}s_{\boldsymbol X},\notag\\
 &-D(\widehat X)-\rho(s_{\boldsymbol X})-X_0
       -2\alpha(X)
 \bigr),\label{alt:mth:A2}\\
 \overline S_1\boldsymbol X=\bigl(
 &2\widehat X_{\Lambda,<0}-X_0+\widehat X_0
       -\rho(s_{\boldsymbol X})-2\alpha(X),\notag\\
 &2X_{\Lambda,>0}-s_{\boldsymbol X}
       -\rho(s_{\boldsymbol X})-2\alpha(X)
       -2(\Delta^*)^{-1}s_{\boldsymbol X}
 \bigr),\label{alt:mth:S1}\\
 \overline S_2\boldsymbol X=\bigl(
 &2\widehat X_{\Lambda,<0}-s_{\boldsymbol X}
       +\rho(s_{\boldsymbol X})-2\beta(\widehat X)
       -2\Delta^{-1}s_{\boldsymbol X},\notag\\
 &2X_{\Lambda,>0}+X_0-\widehat X_0
       +\rho(s_{\boldsymbol X})-2\beta(\widehat X)
 \bigr).\label{alt:mth:S2}
\end{align}
The same argument as in the proof of Lemma~\ref{mth:decomposition-lemma}
shows that the maps \eqref{alt:mth:A1}--\eqref{alt:mth:S2} satisfy
\[
 \overline R=\overline A_1+\overline S_1
            =\overline A_2+\overline S_2,\qquad
 \overline A_i^*=-\overline A_i\quad(i=1,2),\qquad
 \overline S_1^*=\overline S_2.
\]

\begin{lem}\label{alt:mth:homomorphisms}
For $\boldsymbol X,\boldsymbol Y\in\fg$,
 one has
\begin{align}
 \overline S_1([\overline A_2\boldsymbol X,\boldsymbol Y]
       +[\boldsymbol X,\overline A_2\boldsymbol Y])
   &=[\overline S_1\boldsymbol X,\overline S_1\boldsymbol Y],\label{alt:mth:hom1}\\
 \overline S_2([\overline A_1\boldsymbol X,\boldsymbol Y]
       +[\boldsymbol X,\overline A_1\boldsymbol Y])
   &=[\overline S_2\boldsymbol X,\overline S_2\boldsymbol Y].\label{alt:mth:hom2}
\end{align}
\end{lem}
\begin{prf}
We first prove \eqref{alt:mth:hom1}. Write
\[
 \mathcal B(\boldsymbol X,\boldsymbol Y)
 =[\overline A_2\boldsymbol X,\boldsymbol Y]
  +[\boldsymbol X,\overline A_2\boldsymbol Y].
\]
Both sides of \eqref{alt:mth:hom1} are bilinear and skew-symmetric.
We use the decomposition
\[
 (X,\widehat X)
 =(X_{\Lambda,<0},\widehat X_{\Lambda,>0})
  +(X_{\Lambda,>0},0)+(0,\widehat X_{\Lambda,<0})+(X_0,\widehat X_0).
\]

Suppose first that $X=X_{\Lambda,<0}$ and
$\widehat X=\widehat X_{\Lambda,>0}$. By \eqref{alt:mth:A2} and
\eqref{alt:mth:S1},
$\overline A_2\boldsymbol X=-\boldsymbol X$ and
$\overline S_1\boldsymbol X=0$. Hence
\[
 \mathcal B(\boldsymbol X,\boldsymbol Y)
 =[\boldsymbol X,(\overline A_2-\operatorname{Id})\boldsymbol Y].
\]
The first and second components of
$(\overline A_2-\operatorname{Id})\boldsymbol Y$ contain only
nonpositive and nonnegative powers of $\Lambda$, respectively.
Thus the corresponding components of $\mathcal B(\boldsymbol X,\boldsymbol Y)$
are strictly negative and strictly positive, and
$\overline S_1\mathcal B(\boldsymbol X,\boldsymbol Y)=0$.
This proves \eqref{alt:mth:hom1} in this case.

It remains to consider pairs of elements of the forms $(P,0)$,
$(0,N)$, and $(u,v)$, where $P=P_{\Lambda,>0}$,
$N=N_{\Lambda,<0}$, and $u,v\in\mathcal F$.
For $(P,0)$ and $(Q,0)$ with $Q=Q_{\Lambda,>0}$, we have
\[
 \mathcal B((P,0),(Q,0))=(2C,0),\qquad
 C=[P-\alpha(P),Q-\alpha(Q)].
\]
The operator $C$ contains only strictly positive powers of $\Lambda$.
Since $P-\alpha(P)$ and $Q-\alpha(Q)$ both annihilate $1$,
we have $\alpha(C)=C(1)=0$. By \eqref{alt:mth:S1}, both sides of
\eqref{alt:mth:hom1} are therefore equal to $(0,4C)$.

For each of the pairs $((0,N),(0,M))$, $((P,0),(0,N))$, and
$((0,N),(u,v))$, where $M=M_{\Lambda,<0}$, substitution in
\eqref{alt:mth:A2} gives $\mathcal B=(0,K)$ with $K=K_{\Lambda,<0}$.
Applying \eqref{alt:mth:S1} to both sides gives the same pair $(2K,0)$.

For two zero-order elements $(u,v)$ and $(w,z)$, put $f=u+v$ and
$g=w+z$. Then
\[
 \mathcal B((u,v),(w,z))
 =\bigl(2[\Delta^{-1}\cdot f,w]+2[u,\Delta^{-1}\cdot g],0\bigr).
\]
Its first component is strictly negative, so $\overline S_1\mathcal B=0$.
The first components of $\overline S_1(u,v)$ and $\overline S_1(w,z)$
are coefficient functions and hence commute. For the second components,
\eqref{alt:mth:S1} and \eqref{mth:rho-conjugations} give
\[
 (\overline S_1(u,v))_2
 =-(\Delta^*)^{-1}\cdot\Lambda^{-1}\bigl(\rho(f)+f\bigr)\cdot\Delta^*,
\]
and likewise with $g$ in place of $f$. Their commutator also vanishes.

Finally, consider $(P,0)$ and $(u,v)$, with $f=u+v$. In this case
\[
 \mathcal B((P,0),(u,v))=(B,0),\qquad
 B=[P,f-\rho(f)+2\Delta^{-1}\cdot f].
\]
By \eqref{alt:mth:S1}, equality of the two components in
\eqref{alt:mth:hom1} reduces to
\begin{align}
 B_0+\rho(B_0)+2\alpha(B)&=0,
 \label{alt:mth:positive-zero-residue}\\
 [P-\alpha(P),\rho(f)+f+2(\Delta^*)^{-1}\cdot f]
 &=-B_{\Lambda,>0}+(\Delta^*)^{-1}\cdot B_0.
 \label{alt:mth:positive-zero-commutator}
\end{align}
By linearity, it suffices to take $P=a\Lambda^m$, $m\geq1$.
Using Lemma \ref{alt:mth:rho-telescoping} and \eqref{lambda-delta}, we obtain
\begin{equation}\label{alt:mth:B-expansion}
 B=-2a\left(\sum_{j=0}^{m-1}f^{(j)}\right)\Lambda^m
   +2\sum_{\ell\geq1}
    \bigl(af^{(m-\ell)}-(af)^{(-\ell)}\bigr)\Lambda^{m-\ell}.
\end{equation}
In particular,
\[
 B_0=2(1-\Lambda^{-m})(af),\qquad
 \alpha(B)=-2\sum_{j=0}^{m-1}(af)^{(-j)}.
\]
The second identity in Lemma \ref{alt:mth:rho-telescoping}, applied to $af$,
now gives $B_0+\rho(B_0)=-2\alpha(B)$, proving
\eqref{alt:mth:positive-zero-residue}.
For \eqref{alt:mth:positive-zero-commutator}, expand
$(\Delta^*)^{-1}$ by \eqref{lambda-delta} and substitute
\eqref{alt:mth:B-expansion}. Comparing the coefficients of
$\Lambda^r$ for $1\leq r<m$, $r=m$, and $r>m$, using
\eqref{alt:mth:rho-telescoping} at $r=m$, gives the identity.
This completes the proof of \eqref{alt:mth:hom1}.

To prove \eqref{alt:mth:hom2}, define the reflection $\sigma$ by
\[
 \sigma\Bigl(\sum_j a_j(s)\Lambda^j\Bigr)
 =\sum_j a_j(-s)\Lambda^{-j},
 \qquad
 \Omega(X,\widehat X)=(\sigma\widehat X,\sigma X).
\]
Then $\Omega$ is an involutive Lie algebra automorphism of $\fg$.
The reflection $\sigma$ interchanges positive and negative powers
of $\Lambda$, interchanges $\Delta^{-1}$ and $(\Delta^*)^{-1}$,
and satisfies $\sigma\rho=-\rho\sigma$ on coefficient functions.
Hence \eqref{alt:mth:A1}--\eqref{alt:mth:S2} give
\[
 \Omega\overline A_2=\overline A_1\Omega,\qquad
 \Omega\overline S_1=\overline S_2\Omega.
\]
Applying $\Omega$ to \eqref{alt:mth:hom1} with arguments
$\Omega\boldsymbol X$ and $\Omega\boldsymbol Y$ proves
\eqref{alt:mth:hom2}.
\end{prf}

The following theorem follows by the same argument as in the proof
of Theorem~\ref{mth:second-tensor}, using the decomposition of $\overline R$ given by
\eqref{alt:mth:A1}--\eqref{alt:mth:S2}.
\begin{thm}\label{alt:mth:second-tensor}
For functionals $F,G$ on $\mathcal U_{N,M}$,
the quadratic Poisson bracket is
\[
 \{F,G\}_2(\mathbf A)
 =\left\langle
    \frac{\delta F}{\delta\mathbf A},
    \overline P_2(\mathbf A)\frac{\delta G}{\delta\mathbf A}
   \right\rangle,
\]
where, for $\mathbf A=(A,\widehat A)$, the quadratic Poisson tensor
\[
 \overline P_2(\mathbf A):
 T_{\mathbf A}^*\mathcal U_{N,M}
 \longrightarrow T_{\mathbf A}\mathcal U_{N,M}
\]
is given by
\[
 \overline P_2(\mathbf A)(X,\hat X)
 =\bigl(
    \overline P_2^{(1)}(\mathbf A)(X,\hat X),
    \overline P_2^{(2)}(\mathbf A)(X,\hat X)
   \bigr),
\]
where
\begin{align}
 \overline P_2^{(1)}(\mathbf A)(X,\hat X)
 ={}&(AX)_{\Lambda,\geq1}A
       -A(XA)_{\Lambda,\geq1}+(\hat X\hat A)_{\Lambda,<0}A
       -A(\hat A\hat X)_{\Lambda,<0}\notag\\
 &+\left[
      A,(AX\Delta^{-1})_{\Lambda,[0]}
       +(\hat X\hat A(\Delta^*)^{-1})_{\Lambda,[0]}
    \right]-\frac12\left[[\hat X,\hat A]_{\Lambda,[0]},A\right]\notag\\
 &-\frac12\left(
      [X,A]_{\Lambda,[0]}A
      +A[X,A]_{\Lambda,[0]}
    \right)
       -\Delta^{-1}cA
       +\frac12[\rho(c),A],
 \label{alt:mth:second-first}\\[3pt]
 \overline P_2^{(2)}(\mathbf A)(X,\hat X)
 ={}&(XA)_{\Lambda,\geq1}\hat A
       -\hat A(AX)_{\Lambda,\geq1}+(\hat A\hat X)_{\Lambda,<0}\hat A
       -\hat A(\hat X\hat A)_{\Lambda,<0}\notag\\
 &+\left[
      \hat A,(AX\Delta^{-1})_{\Lambda,[0]}
       +(\hat X\hat A(\Delta^*)^{-1})_{\Lambda,[0]}
    \right]+\frac12\left[[X,A]_{\Lambda,[0]},\hat A\right]\notag\\
 &-\frac12\left(
      [\hat X,\hat A]_{\Lambda,[0]}\hat A
      +\hat A[\hat X,\hat A]_{\Lambda,[0]}
    \right)-\hat A(\Delta^*)^{-1}c
       +\frac12[\rho(c),\hat A].
 \label{alt:mth:second-second}
\end{align}
with
$
 c=[X,A]_{\Lambda,[0]}
   +[\widehat X,\widehat A]_{\Lambda,[0]}.
$
The Poisson tensors $\overline P_1$ and $\overline P_2$ are compatible.
\end{thm}

The alternative $R$-matrix $\overline R$ yields a second
bi-Hamiltonian representation of the same mToda flows.
Since $\overline R(X,\widehat X)=R(X,-\widehat X)$, the Hamiltonians
in \eqref{mth:Hamiltonians} are unchanged for the first family and
change sign for the second.

\begin{thm}\label{alt:mth:bihamiltonian}
With $A^{1/N}=L_1$ and $\widehat A^{1/M}=L_2$, define, for $k\geq1$,
\[
 \overline H_k^{(1)}
 =\frac{N}{k}\langle A^{k/N}\rangle,\qquad
 \overline H_k^{(2)}
 =\frac{M}{k}\langle\widehat A^{k/M}\rangle.
\]
Then the two families of flows satisfy
\begin{align}
 \frac{\partial\mathbf A}{\partial x_k^{(1)}}
 &=\overline P_2(\mathbf A)
   \frac{\delta\overline H_k^{(1)}}{\delta\mathbf A}
  =\overline P_1(\mathbf A)
   \frac{\delta\overline H_{k+N}^{(1)}}{\delta\mathbf A},
 \label{alt:mth:first-hamiltonian-flow}\\
 \frac{\partial\mathbf A}{\partial x_k^{(2)}}
 &=\overline P_2(\mathbf A)
   \frac{\delta\overline H_k^{(2)}}{\delta\mathbf A}
  =\overline P_1(\mathbf A)
   \frac{\delta\overline H_{k+M}^{(2)}}{\delta\mathbf A}.
 \label{alt:mth:second-hamiltonian-flow}
\end{align}
\end{thm}

\begin{prf}
With these Hamiltonians, the calculation in the proof of
Theorem~\ref{mth:bihamiltonian} gives the Lax generators
$(L_1^k)_{\Delta,\geq1}$ and $(L_2^k)_{\Delta^*,\geq1}$ for the
first and second families, respectively.
\end{prf}

\end{document}